\documentclass[11pt,a4paper]{article}
\usepackage[margin=25mm]{geometry}
\usepackage[T1]{fontenc}
\usepackage{tgtermes}
\usepackage{natbib}
\usepackage{microtype}
\usepackage{amsmath,amssymb,braket,booktabs,array,graphicx,calc}
\usepackage{xurl,xcolor}
\usepackage{hyperref}
\hypersetup{hidelinks}
\setcitestyle{authoryear,round,aysep={},yysep={;}}

\usepackage{algorithm,algpseudocode}
\algrenewcommand\algorithmicrequire{\textbf{Input:}}
\algrenewcommand\algorithmicensure{\textbf{Output:}}
\title{Partial Multi-Angle QAOA for Constrained Portfolio Optimization: Trade-off between Solution Quality and Training Cost}
\author{Shouwei Hu$^{1}$ \qquad Xi Li$^{2}$ \qquad Zhihao Liu$^{1,*}$\\[5pt]
\small $^{1}$Southeast University, Nanjing 211189, China\\
\small $^{2}$Henan University, Kaifeng 475001, China\\
\small \texttt{230239520@seu.edu.cn}, \texttt{lixi\_nuli@yeah.net}\\
\small $^{*}$Corresponding author\quad \texttt{liuzhtopic@163.com}}
\date{}
\begin{document}
\maketitle
\begin{abstract}
For constrained portfolio optimization, we introduce a partial multi-angle (PMA) parameterization within a constraint-preserving QAOA circuit comprising the Dicke state and a ring XY mixer. Each local-field term receives an independent evolution parameter, while the Ising coupling terms retain a shared parameter in each layer. PMA preserves the gate sequence and logical gate count, with a parameter count linear in the number of assets. Analysis of single-edge XY evolution relates local-field parameter variations to measurement probabilities through relative phases and interference. We compare four nested parameterizations using layerwise Adam optimization with parameter interpolation and full-parameter retraining. Experiments based on Chinese A-share market data cover nine sizes from 6 to 14 assets, with 100 paired instances per size. Under the same objective-function evaluation budget, PMA achieves the highest mean approximation ratio and optimal-solution probability at every size. Under the same number of parameter updates, full term-wise cost parameterization achieves higher overall solution quality but incurs gradient evaluation costs that grow quadratically for dense couplings, compared with linear growth for PMA. Extended training yields larger overall quality gains for full cost parameterization, whereas PMA achieves greater gains per additional evaluation across all sizes. Noisy parameter-transfer experiments preserve the main performance ranking, although differences diminish with increasing circuit size. These results support selective local-field parameterization as an effective approach to managing the trade-off between solution quality and training cost under the conditions studied.

\medskip\noindent\textbf{Keywords:} quantum approximate optimization algorithm; constrained portfolio optimization; XY mixer; partial multi-angle parameterization; training cost
\end{abstract}

\hypertarget{sec:1}{%
\section{Introduction}\label{sec:1}}

Variational quantum algorithms (VQAs) have been widely studied for quantum chemistry and combinatorial optimization in the noisy intermediate-scale quantum (NISQ) era \citep{ref1,ref2,ref3,ref4,ref5}. These algorithms prepare quantum states using parameterized quantum circuits, estimate the objective function from measurement outcomes, and iteratively update the circuit parameters using a classical optimizer, forming a hybrid quantum--classical optimization procedure. The quantum approximate optimization algorithm (QAOA) is a representative VQA for combinatorial optimization \citep{ref6,ref7,ref8}. Its alternating evolution structure is inspired by quantum adiabatic optimization: discretizing continuous evolution under a slowly varying Hamiltonian and applying a product-formula decomposition yields a sequence of alternating evolutions generated by the cost and mixer Hamiltonians. In QAOA, the cost and mixer evolution angles serve as variational parameters in a hybrid quantum--classical optimization loop. At each iteration, the classical optimizer updates the circuit parameters using the expectation value of the cost Hamiltonian estimated from measurements on the quantum processor. The solutions are obtained by sampling the optimized circuit in the computational basis \citep{ref6,ref9}. The evolution parameters are thus determined through variational optimization, which requires repeated objective function evaluations \citep{ref2,ref10,ref11}. When gradient components are evaluated separately, the number of independent parameters determines the objective-function evaluation cost per iteration, which in turn determines the number of optimization iterations possible within a fixed evaluation budget. The central objective of this study is therefore to determine how parameter sharing among the terms of the cost Hamiltonian affects the trade-off between solution quality and training cost at a fixed circuit depth.

Constrained portfolio optimization is a fundamental combinatorial optimization problem in quantitative finance that seeks to balance expected return and risk subject to a budget constraint \citep{ref12}. Prior research has formulated mean-variance portfolio models as quadratic unconstrained binary optimization (QUBO) problems or equivalent Ising models. Quantum annealing, the variational quantum eigensolver (VQE), and other gate-based variational algorithms have been applied to these formulations to search for ground states of the cost Hamiltonian \citep{ref13,ref14,ref15,ref16}. The fixed-cardinality constraint is commonly incorporated into the objective function through a penalty term. This approach, however, requires a suitable choice of penalty coefficients and may still yield infeasible measurement outcomes. To preserve feasibility directly during quantum evolution, Hadfield et al.~generalized QAOA to the quantum alternating operator ansatz, which accommodates constraint-preserving mixers and feasible initial states for optimization within the feasible subspace \citep{ref17}. Subsequent studies have investigated XY mixers and other constraint-preserving mixers through theoretical analysis, numerical studies, and circuit constructions \citep{ref18,ref19,ref20}. For the selection of \(k\) assets from \(n\) candidates, the Dicke state provides an equal-amplitude superposition of all feasible computational basis states with Hamming weight \(k\), while the XY mixer preserves this subspace by conserving the total excitation number \citep{ref17,ref18,ref21}. The choice of mixer topology influences the transitions between feasible basis states and circuit implementation costs, while the associated dynamical Lie algebra has implications for circuit trainability \citep{ref22}.  Beyond the mixer topology, the alignment between the initial state and the mixer Hamiltonian can also substantially affect QAOA performance, as demonstrated by He et al. for constrained portfolio optimization \citep{ref21}. These studies provide the theoretical foundations and circuit constructions for initial-state preparation and mixing operations under a fixed-cardinality constraint. However, constraint preservation alone does not determine how variational degrees of freedom should be distributed among the terms of the cost Hamiltonian to achieve a favorable trade-off between solution quality and training cost. To address this issue, we investigate parameter sharing among the single-qubit local-field terms and the two-qubit Ising coupling terms, with particular emphasis on how assigning independent evolution parameters to the local-field terms affects solution quality and objective-function evaluation cost.

For a fixed circuit structure, shared and fully term-wise parameterizations represent the two extremes of parameter dimensionality: the former reduces the optimization dimensionality through parameter sharing, whereas the latter enhances circuit expressivity by independently tuning each Hamiltonian term but incurs a higher gradient evaluation cost \citep{ref23}. When gradient components are estimated individually, a larger number of independent parameters increases the number of objective function evaluations required per iteration, which in turn limits the number of optimization iterations possible within a fixed evaluation budget. Higher circuit expressivity therefore does not necessarily yield better solution quality under limited training resources, and parameterizations should be evaluated in terms of both solution quality and training cost. Related research has explored training strategies and parameter representations to improve this trade-off. Studies of layerwise retraining and freezing in multi-angle QAOA indicate that permanently freezing parameters in previously trained layers can hinder their adaptation to newly added layers. Cyclic retraining or selective freezing is therefore used to reconcile solution quality with training overhead \citep{ref24}. For MaxCut on a ring, Wang et al.~used a fermionic representation and symmetries to simplify parameter search, illustrating how problem structure can support parameter reduction \citep{ref25}. The Fourier parameterization proposed by Zhou et al.~exploits the smooth variation and low-frequency structure of high-quality parameters across layers, using a low-dimensional representation to reduce the difficulty of high-dimensional optimization \citep{ref9}. Research on parameter scaling for weighted problems further shows that the scale of Hamiltonian coefficients is an important factor affecting optimization behavior \citep{ref26}. Beyond parameter representations and update strategies, Barkoutsos et al.~used conditional value-at-risk (CVaR) to aggregate measurement samples, showing that the choice of training objective can improve convergence and solution quality for the combinatorial optimization problems they examined \citep{ref27}. In addition, trainability studies have shown that circuit structure, objective-function form, and parameter dimensionality all affect gradient scales and the ease of parameter optimization \citep{ref28,ref29,ref30}. These findings highlight the need to assess additional variational degrees of freedom in relation to the training strategy and the associated evaluation cost. They provide a basis for investigating the quality gains and training costs of selective parameter sharing under consistent circuit and training conditions.

To address this trade-off, we adopt the partial multi-angle QAOA (PMA-QAOA) parameterization: in each layer, an independent evolution parameter is assigned to the local-field term corresponding to each asset, while all Ising coupling terms and the XY-mixer remain parameter-shared. This structure allows independent control of the phase contributions from individual local-field terms without incurring the high-dimensional optimization cost associated with assigning an independent parameter to every nonzero Ising coupling term. Considering that the fixed-cardinality constraint only ensures that the quantum state remains within the feasible subspace but does not eliminate the non-convexity and inter-layer coupling in the multi-layer parameterized objective, we adopt a layer-wise Adam procedure that combines layer-wise linear interpolation with full-parameter retraining, thereby establishing consistent optimization conditions for different parameter-sharing structures. To clarify the role of the parameter-sharing scheme, we construct four parameterization forms under identical initial-state, mixer, layer-wise Adam, and gradient-estimation conditions: the Shared structure uses a single parameter for all local-field and Ising coupling terms; whereas the Block-Shared structure assigns a separate shared parameter to each of these two groups; the PMA structure assigns independent parameters to the local-field terms while retaining a shared parameter for the Ising coupling terms; and the Full-Cost structure additionally assigns an independent parameter to each nonzero Ising coupling term. These four parameterizations define nested parameter spaces. At a fixed circuit depth, the parameter counts of Shared and Block-Shared are independent of the number of assets. The parameter count of PMA grows linearly with the number of assets, whereas that of Full-Cost grows quadratically for densely coupled Ising problems.

The main contributions of this study are summarized as follows. First, we construct the PMA parameterization by introducing independent evolution parameter offsets for the local-field terms. Through an analysis of single-edge XY evolution, we explain how these parameters affect measurement probabilities by controlling relative phases between coupled feasible basis states. We further analyze the inclusion relations among the Shared, Block-Shared, PMA, and Full-Cost parameter spaces and their associated parameter counts and gradient evaluation costs. Second, using a common layerwise Adam procedure, we compare the four parameterizations under the same objective-function evaluation budget per layer and the same number of optimization iterations per layer. PMA achieves the highest mean approximation ratio and optimal-solution probability across all nine problem sizes under the same evaluation budget, whereas Full-Cost achieves higher overall solution quality under the same number of iterations at a greater evaluation cost. Third, we quantify the quality gains per additional objective-function evaluation when training is extended using learning-rate decay and an energy-convergence criterion. Full-Cost yields larger overall quality gains, while PMA achieves higher incremental resource efficiency across all nine sizes. Full circuit simulations, noisy parameter-transfer experiments, and comparisons with existing training strategies further assess numerical consistency and the dependence of performance on implementation conditions and training choices.

The remainder of this study is organized as follows. Section~\ref{sec:2} formulates the Ising model for constrained portfolio optimization, introduces the Dicke initial state, the ring XY mixer and its Trotter implementation, and presents the complete shared-parameter QAOA circuit as the methodological baseline. Section~\ref{sec:3} proposes the PMA-QAOA parameterized circuit, analyzes the mechanism by which independent evolution parameters for the local-field terms affect the relative phases and measurement probabilities, compares the parameter degrees of freedom and gradient-evaluation costs of the different parameterizations. It also describes the layerwise optimization procedure based on parameter inheritance and retraining of all parameters. Section~\ref{sec:4} compares the solution quality and training cost of different parameter structures under same evaluation budgets, identical update counts, and an energy-convergence criterion, Full quantum-circuit validation, noisy parameter-transfer experiments, and comparisons with methods from the literature are further presented. Section~\ref{sec:5} summarizes the main conclusions, discusses the limitations of this study, and outlines directions for future work.

\hypertarget{sec:2}{%
\section{Problem Formulation and Constraint-Preserving QAOA Circuit}\label{sec:2}}

\hypertarget{sec:2.1}{%
\subsection{Portfolio Optimization Model and Ising Mapping}\label{sec:2.1}}

We consider a constrained portfolio optimization problem based on the Markowitz mean--variance framework \citep{ref12}, in which \(k\) assets are selected from \(n\) candidates according to their expected returns and covariances. The binary variable \(x_i\in\{0,1\}\) indicates whether asset \(i\) is included in the portfolio. Let \(\mu=(\mu_1,\ldots,\mu_n)^{\mathsf T}\) denote the vector of expected asset returns and \(\Sigma=(\sigma_{ij})\) the symmetric covariance matrix. Portfolio risk and expected return are represented by the quadratic term \(x^{\mathsf T}\Sigma x\) and the linear term \(\mu^{\mathsf T}x\), respectively. With the risk-aversion coefficient \(q\) controlling their relative weighting, the resulting constrained binary quadratic optimization problem is formulated as

\begin{equation}
\begin{aligned}
\min_{x\in\{0,1\}^n}\quad &f(x)=q\,x^{\mathsf T}\Sigma x-\mu^{\mathsf T}x,\\
\mathrm{subject\ to}\quad &\sum_{i=1}^{n}x_i=k.
\end{aligned}
\end{equation}

The equality constraint specifies the number of assets held in the portfolio and is referred to as the fixed-cardinality constraint. We set \(k=\lfloor n/2 \rfloor\) and use this model to evaluate the solution quality and training cost of different parameter-sharing structures in constraint-preserving QAOA. Using \(x_i^2=x_i\) and the symmetry of the covariance matrix, the cost function can be written as

\begin{equation}
f(x)=\sum_{i=1}^{n}(q\sigma_{ii}-\mu_i)x_i+2q\sum_{i<j}\sigma_{ij}x_ix_j.
\end{equation}

Mapping binary quadratic models to Ising Hamiltonians is a fundamental step in applying quantum algorithms to many classical combinatorial optimization problems \citep{ref13}. The operator substitution \(x_i \to (I - Z_i)/2\) maps the objective function to a cost Hamiltonian \(H_C\) composed of Pauli-\(Z\) operators.

\begin{equation}
\begin{aligned}
H_C &= \sum_{i=1}^{n}h_iZ_i+\sum_{i<j}\kappa_{ij}Z_iZ_j,\\
h_i &= \frac{\mu_i}{2}-\frac{q}{2}\sum_{j=1}^{n}\sigma_{ij},\\
\kappa_{ij} &= \frac{q}{2}\sigma_{ij}.
\end{aligned}
\end{equation}

Here, the constant term in \(H_C\) has been omitted, as it contributes only a global phase during evolution and therefore affects neither computational-basis measurement probabilities nor the optimal variational parameters. The coefficient \(h_i\) specifies the local field acting on qubit \(i\), and \(\kappa_{ij}\) specifies the Ising coupling between qubits \(i\) and \(j\). Let \(\gamma_l\) denote the cost evolution parameter in layer \(l\). Up to the global phase associated with the constant term, the unitary evolution generated by the cost Hamiltonian is

\begin{equation}
U_C(\gamma_l)=e^{-i\gamma_l H_C}
=\prod_{i=1}^{n}e^{-i\gamma_l h_iZ_i}
\prod_{i<j}e^{-i\gamma_l\kappa_{ij}Z_iZ_j}.
\end{equation}

The mutual commutativity of all local-field and Ising coupling terms ensures that this product decomposition is exact. The equality constraint \(\sum_i x_i = k\) is enforced through the Dicke initial state and the XY mixer described below, without introducing a penalty term into the cost function. The set of feasible computational-basis bitstrings and the corresponding subspace are denoted by

\begin{equation}
\begin{aligned}
\Omega_k&=\left\{x\in\{0,1\}^n:\sum_i x_i=k\right\},\\
\mathcal H_k&=\operatorname{span}\{|x\rangle:x\in\Omega_k\},
\end{aligned}
\end{equation}

respectively, with \(\dim\mathcal H_k=\binom nk\).

\hypertarget{sec:2.2}{%
\subsection{Dicke State and Constraint Preservation}\label{sec:2.2}}

The Dicke state is an equal-amplitude superposition of all computational basis states satisfying the fixed-cardinality constraint \citep{ref21,ref31}:

\begin{equation}
|D_k^n\rangle=\binom nk^{-1/2}\sum_{x\in\Omega_k}|x\rangle.
\end{equation}

Following the notation used for constraint-preserving XY mixers in \citet{ref32}, we define the total excitation-number operator as

\begin{equation}
\mathcal N=\sum_{i=1}^{n}\frac{I-Z_i}{2}.
\end{equation}

For every \(x\in\Omega_k\), we have \(\mathcal N|x\rangle=k|x\rangle\), and hence \(|D_k^n\rangle\in\mathcal H_k\). Apart from the constant term, the cost Hamiltonian contains only \(Z_i\) and \(Z_iZ_j\) terms, while \(\mathcal N\) is a linear combination of Pauli-\(Z\) operators and the identity operator. Since these operators commute pairwise,

\begin{equation}
[Z_i,\mathcal N]=[Z_iZ_j,\mathcal N]=0
\quad\Longrightarrow\quad
[H_C,\mathcal N]=0.
\end{equation}

The unitaries generated by the single-qubit and two-qubit terms therefore commute with \(\mathcal N\), irrespective of whether their evolution angles are shared or independently parameterized. Provided that the mixing layer also conserves the total excitation number, the quantum state remains within \(\mathcal H_k\) throughout the evolution.

We use the Dicke state as the common initial state for all parameterizations and the deterministic methods for preparing Dicke states are available. For example, Bärtschi and Eidenbenz proposed an ancilla-free construction with \(O(kn)\) gates and depth \(O(n)\) and discussed its implementation on a linear nearest-neighbor architecture \citep{ref33}. Since this study focuses on the variational degrees of freedom associated with the cost evolution and their training cost, the details of the state-preparation circuit are not developed further.

\hypertarget{sec:2.3}{%
\subsection{Ring XY Mixer and Trotter Implementation}\label{sec:2.3}}

The mixer Hamiltonian \(H_M\) generates coherent transitions between feasible computational basis states while conserving the total excitation number. Its elementary interaction is the XY term

\begin{equation}
H_{XY}^{(i,j)} = \frac{1}{2}(X_i X_j + Y_i Y_j)
\end{equation}

This term exchanges excitations only between \(|01\rangle\) and \(|10\rangle\) and therefore conserves the total excitation number, ensuring that QAOA initialized in the Dicke state remains within the feasible subspace of fixed Hamming weight \citep{ref18}. The quantum alternating operator ansatz provides a general framework for such constraint-preserving mixers \citep{ref17}. Related studies have also systematically examined constraint encoding, mixer construction, and gate decompositions \citep{ref19,ref20}. Specifically, the action of the XY term on the two-qubit computational basis is

\begin{equation}
\begin{aligned}
H_{XY}^{(i,j)}|01\rangle&=|10\rangle,\quad
H_{XY}^{(i,j)}|10\rangle=|01\rangle,\\
H_{XY}^{(i,j)}|00\rangle&=H_{XY}^{(i,j)}|11\rangle=0.
\end{aligned}
\end{equation}

It follows that \(\left[ H_{XY}^{(i,j)},\mathcal N\right]=0\), so evolution generated by these interactions preserves the fixed-cardinality constraint. XY mixers can be defined on edge sets corresponding to different connectivity topologies. We adopt a ring topology with the edge set

\begin{equation}
\mathcal E_{\mathrm{ring}}=\{(1,2),(2,3),\ldots,(n-1,n),(n,1)\},
\end{equation}

For a circuit of depth \(p\), let \(l\in\{1,\ldots,p\}\) index the layers and \(\beta_l\) denote the shared mixing parameter in layer \(l\). The mixer Hamiltonian and its corresponding unitary evolution are

\begin{equation}
H_M=\sum_{(i,j)\in\mathcal E_{\mathrm{ring}}}H_{XY}^{(i,j)},\qquad
U_M(\beta_l)=e^{-i\beta_lH_M}.
\end{equation}

The ring graph contains \(n\) edges, whereas the complete graph contains \(n(n-1)/2\) edges. The choice of topology determines the connectivity within the feasible subspace and affects hardware implementation costs, while the associated dynamical Lie algebra has implications for reachability and trainability \citep{ref22}. We adopt the ring topology throughout to establish a common circuit structure for comparing different cost parameterizations, with the number of mixing edges scaling linearly with the number of qubits. To implement the corresponding mixer evolution, we use a first-order Trotter product formula to approximate \(U_M(\beta_l)\), as XY interactions on edges sharing a vertex generally do not commute. Specifically, we apply greedy edge coloring to \(\mathcal E_{\mathrm{ring}}\) to partition the edge set into matchings:

\begin{equation}
\mathcal E_{\mathrm{ring}}=\bigsqcup_{g=1}^{G}\mathcal M_g,
\end{equation}

where each \(\mathcal M_g\) is a matching, meaning that no two distinct edges in the group share a vertex. Operations within a group act on disjoint qubit pairs and can be executed in parallel, while the groups are applied in a fixed order. Let \(S\) be the number of Trotter steps and \(\Delta\beta_l=\beta_l/S\). The evolution under the mixer Hamiltonian is then approximated by

\begin{equation}
\begin{aligned}
U_M(\beta_l)&\approx U_M^{(S)}(\beta_l)\\
&=\left[\prod_{g=1}^{G}\prod_{(i,j)\in\mathcal M_g}
e^{-i\Delta\beta_l H_{XY}^{(i,j)}}\right]^S.
\end{aligned}
\end{equation}

Since \(X_iX_j\) and \(Y_iY_j\) commute on the same edge, the corresponding unitary can be decomposed into \(R_{xx}\) and \(R_{yy}\) gates:

\begin{equation}
\exp(-i\Delta\beta_l H_{XY}^{(i,j)})=R_{xx}^{(i,j)}(\Delta\beta_l)R_{yy}^{(i,j)}(\Delta\beta_l),
\end{equation}

where \(R_{xx}(\theta)=\exp(-i\theta X\otimes X/2)\) and \(R_{yy}(\theta)=\exp(-i\theta Y\otimes Y/2)\). This decomposition is exact for a single edge; the first-order Trotter error arises from combining different matching groups. For finite \(S\), each implemented of \(H_{XY}\) gate pair conserves the total excitation number, so the approximate mixing evolution still strictly preserves \(\mathcal H_k\).

Combining the Dicke initial state, the cost evolution, and the Trotterized mixing evolution gives the complete shared-parameter QAOA circuit of depth \(p\):

\begin{equation}
\begin{aligned}
|\psi_{\mathrm{shared}}(\Theta_{\mathrm{shared}})\rangle
&={\prod}_{l=1}^{p}
\left[U_M^{(S)}(\beta_l)U_C(\gamma_l)\right]|D_k^n\rangle,\\
\Theta_{\mathrm{shared}}&=(\gamma_1,\beta_1,\ldots,\gamma_p,\beta_p).
\end{aligned}
\end{equation}

In each layer, \(\gamma_l\) and \(\beta_l\) control the cost and mixing evolutions, respectively, giving a total of \(2p\) trainable parameters.

\hypertarget{sec:3}{%
\section{Parameterization Design and Training Method for Partial Multi-Angle QAOA}\label{sec:3}}

Building on the constraint-preserving circuit introduced in Section~\ref{sec:2}, we construct a PMA-QAOA ansatz with independent parameters for the local-field terms and examine how these additional degrees of freedom act through relative phases and interference during subsequent mixer evolution. We then compare the trainable parameter counts and gradient evaluation costs of different parameter-sharing structures and present a layerwise Adam optimization procedure that combines parameter transfer between successive depths with retraining of all parameters. These specifications define the parameterizations and training settings for the subsequent numerical comparisons of solution quality and training cost.

\hypertarget{sec:3.1}{%
\subsection{Circuit Design with Partial Multi-Angle Parameterization}\label{sec:3.1}}

Starting from shared-parameter QAOA, we introduce an independent evolution-parameter offset for each local-field term. This removes parameter sharing among the local-field terms and between the local-field and Ising coupling terms, while retaining a single shared parameter for all Ising coupling terms within each layer. Let \(\mathcal E_C=\{(i,j):i<j,\ \kappa_{ij}\ne0\}\) denote the edge set of nonzero Ising coupling terms. Using the cost Hamiltonian \(H_C\) defined in Section~\ref{sec:2.1}, the shared-parameter cost Hamiltonian evolution in layer \(l\) is written as

\begin{equation}
\begin{aligned}
U_C(\gamma_l)&=e^{-i\gamma_lH_C},\\
H_C&=\sum_{i=1}^{n}h_iZ_i+\sum_{(i,j)\in\mathcal E_C}\kappa_{ij}Z_iZ_j.
\end{aligned}
\end{equation}

Here, a single evolution parameter \(\gamma_l\) controls all local-field and Ising coupling terms. To adjust the evolution phase of each local-field term independently, we introduce a parameter offset \(\delta_{i,l}\) relative to \(\gamma_l\) for each \(h_iZ_i\) and define the parameterized generator for layer \(l\) as

\begin{equation}
\begin{aligned}
K_l
&=\gamma_lH_C+\sum_{i=1}^{n}\delta_{i,l}h_iZ_i\\
&=\sum_{i=1}^{n}(\gamma_l+\delta_{i,l})h_iZ_i
+\gamma_l\sum_{(i,j)\in\mathcal E_C}\kappa_{ij}Z_iZ_j.
\end{aligned}
\end{equation}

Defining \(\gamma_{i,l}=\gamma_l+\delta_{i,l}\) assigns an independent evolution parameter to each single-qubit local-field term \(Z_i\), while all two-qubit Ising coupling terms \(Z_iZ_j\) retain the shared parameter \(\gamma_l\). The mutual commutativity of the generator terms yields the exact decomposition

\begin{equation}
\begin{aligned}
\Gamma_l&=(\gamma_{1,l},\ldots,\gamma_{n,l},\gamma_l),\\
U_C(\Gamma_l)&=e^{-iK_l}\\
&=\prod_{i=1}^{n}e^{-i\gamma_{i,l}h_iZ_i}
\prod_{(i,j)\in\mathcal E_C}e^{-i\gamma_l\kappa_{ij}Z_iZ_j}.
\end{aligned}
\end{equation}

We refer to this ansatz as partial multi-angle QAOA (PMA-QAOA), abbreviated as PMA hereafter. This construction retains the original local-field coefficients \(h_i\) and Ising coupling coefficients \(\kappa_{ij}\) while expanding the variational parameter space through a change in parameter sharing. The training objective remains the expectation value of \(H_C\) defined in Section~\ref{sec:2.1}. The offsets \(\delta_{i,l}\) provide an equivalent representation of the local-field parameters relative to the shared parameter \(\gamma_l\). In practice, we optimize \(\gamma_{i,l}\) and \(\gamma_l\) directly, so the offsets are not introduced as separate optimization variables. Setting \(\delta_{i,l}=0\) for all \(i\) within a layer, equivalently \(\gamma_{i,l}=\gamma_l\), recovers the shared-parameter cost evolution in Section~\ref{sec:2.3}. Independent adjustment of the local-field parameters preserves the constraint, so the PMA cost evolution remains within the fixed-cardinality feasible subspace \(\mathcal H_k\). The mixer evolution retains \(U_M^{(S)}(\beta_l)\) defined in Section~\ref{sec:2.3}, with a shared parameter \(\beta_l\) in each layer, ensuring that the full circuit also preserves this subspace. Under the conventions \(R_Z(\theta)=e^{-i\theta Z/2}\) and \(R_{ZZ}(\theta)=e^{-i\theta Z\otimes Z/2}\), the PMA cost evolution admits the gate decomposition

\begin{equation}
U_C(\Gamma_l)
=\prod_{i=1}^{n}R_Z^{(i)}(2h_i\gamma_{i,l})
\prod_{(i,j)\in\mathcal E_C}R_{ZZ}^{(i,j)}(2\kappa_{ij}\gamma_l).
\end{equation}

At depth \(p\), the state prepared by the PMA circuit and its parameter vector are

\begin{equation}
\begin{aligned}
|\psi(\Theta)\rangle&=\prod_{l=1}^{p}
\left[U_M^{(S)}(\beta_l)U_C(\Gamma_l)\right]|D_k^n\rangle,\\
\Theta&=(\Gamma_1,\beta_1,\ldots,\Gamma_p,\beta_p).
\end{aligned}
\end{equation}

Each PMA layer contains \(n\) independent local-field parameters, one shared Ising coupling parameter, and one shared mixer parameter, giving a total of \(p(n+2)\) trainable parameters at depth \(p\). Let \(m=|\mathcal E_C|\). For generic nonzero coefficients, each layer applies \(n\) \(R_Z\) gates, \(m\) \(R_{ZZ}\) gates, and \(2nS\) mixer rotation gates, retaining the same gate sequence and logical gate count as the shared-parameter circuit. The additional degrees of freedom allow term-wise adjustment of the local-field phases. Their effects on measurement probabilities and gradient evaluation costs are analyzed in Sections~\ref{sec:3.2} and~\ref{sec:3.3}, respectively.

\begin{figure}[t]
\centering
\includegraphics[width=\linewidth,height=0.78\textheight,keepaspectratio]{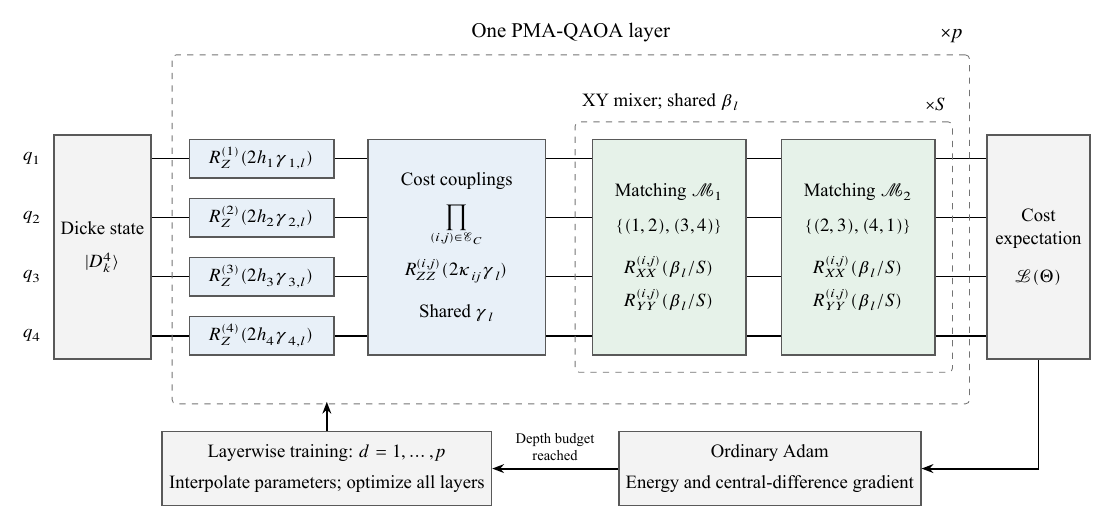}
\caption{Partial multi-angle QAOA circuit and layerwise Adam training framework}\label{fig:3-1}
\end{figure}

Figure~\ref{fig:3-1} illustrates the PMA-QAOA circuit and its layerwise training framework using a four-qubit example. Within each cost layer, the \(R_Z\) gates have independent local-field parameters, whereas the Ising coupling terms share a single parameter. The XY mixer likewise uses one shared parameter per layer. As the circuit depth increases, parameters are transferred through interpolation between layers, and all parameters at the current depth are reoptimized. The detailed procedure is presented in Section~\ref{sec:3.4}.

The training objective is the expectation value of the cost Hamiltonian:

\begin{equation}
\begin{aligned}
\mathcal L(\Theta)&=\langle\psi(\Theta)|H_C|\psi(\Theta)\rangle\\
&=\sum_{x\in\Omega_k}p_\Theta(x)f(x),\\
p_\Theta(x)&=|\langle x|\psi(\Theta)\rangle|^2.
\end{aligned}
\end{equation}

During quantum circuit execution, this expectation value can be estimated from measurement outcomes and used to optimize the parameters \(\Theta\). Without changing the objective function, PMA allows independent adjustment of the local-field evolution parameters to modify the measurement probability distribution over feasible solutions, with the aim of reducing the expected cost.

\hypertarget{sec:3.2}{%
\subsection{Relative-Phase Control through Partial Multi-Angle Parameterization}\label{sec:3.2}}

In layer \(l\) of the PMA-QAOA circuit, the cost evolution \(U_C(\Gamma_l)\) is followed by the mixer evolution \(U_M^{(S)}(\beta_l)\). The local-field parameters \(\gamma_{i,l}\) first modify the relative phases of computational basis states in the feasible subspace. These phase changes subsequently influence measurement probabilities through interference during XY mixer evolution. For an input state \(|\psi_{l-1}\rangle=\sum_{x\in\Omega_k}a_x|x\rangle\), the state after this layer is \(|\psi_l\rangle=U_M^{(S)}(\beta_l)U_C(\Gamma_l)|\psi_{l-1}\rangle\). The relation \(Z_i|x\rangle=(1-2x_i)|x\rangle\) implies that the cost evolution applies a parameter-dependent phase to each computational basis state. Define

\begin{equation}
\begin{aligned}
\chi_l(x)={}&\sum_{a=1}^{n}h_a\gamma_{a,l}(1-2x_a)\\
&+\gamma_l\sum_{(a,b)\in\mathcal E_C}\kappa_{ab}(1-2x_a)(1-2x_b).
\end{aligned}
\end{equation}

Omitting any global phase common to all feasible states, we obtain

\begin{equation}
\begin{aligned}
U_C(\Gamma_l)|x\rangle&=e^{-i\chi_l(x)}|x\rangle,\\
U_C(\Gamma_l)|\psi_{l-1}\rangle&=\sum_{x\in\Omega_k}a_xe^{-i\chi_l(x)}|x\rangle.
\end{aligned}
\end{equation}

The cost evolution modifies relative phases while preserving the computational-basis probabilities \(|a_x|^2\). Consider a ring edge \((i,j)\) whose XY interaction is applied first in the Trotter gate sequence, and a feasible state \(|x\rangle\) with \(x_i=0\) and \(x_j=1\). This interaction couples \(|x\rangle\) to \(|x'\rangle\), where \(x'=x-e_j+e_i\in\Omega_k\) and \(e_i\) denotes the \(i\)th standard basis vector. Exchanging the occupations of qubits \(i\) and \(j\) reverses the eigenvalues of \(Z_i\) and \(Z_j\) while leaving that of \(Z_iZ_j\) unchanged. The difference between the phase functions of these two states before the mixer layer is therefore

\begin{equation}
\begin{aligned}
\chi_l(x')-\chi_l(x)
&=2(h_j\gamma_{j,l}-h_i\gamma_{i,l})\\
&\quad+2\gamma_l\sum_{r\notin\{i,j\}}(\kappa_{jr}-\kappa_{ir})(1-2x_r).
\end{aligned}
\end{equation}

Here, \(\kappa_{jr}=\kappa_{rj}\) follows from the symmetry of the covariance matrix. Under the fixed-cardinality constraint, adding the same constant to all local-field phase coefficients \(h_i\gamma_{i,l}\) produces only a global phase. The relative-phase degrees of freedom are therefore determined by differences between these coefficients. PMA-QAOA independently tunes each \(\gamma_{i,l}\) to control the differences \(h_j\gamma_{j,l}-h_i\gamma_{i,l}\) between local-field phase coefficients. Subsequent XY evolution makes the measurement probabilities depend on the corresponding phase differences through interference. Consider the single-edge generator \(H_{XY}^{(i,j)}=(X_iX_j+Y_iY_j)/2\) only exchanges an excitation between qubits \(i\) and \(j\). Consequently, the amplitude of \(|x'\rangle\) after this evolution receives contributions only from \(|x'\rangle\) and \(|x\rangle\) and can be written as

\begin{equation}
\begin{aligned}
&\langle x'|e^{-i(\beta_l/S)H_{XY}^{(i,j)}}U_C(\Gamma_l)|\psi_{l-1}\rangle\\
&\quad=\cos(\beta_l/S)a_{x'}e^{-i\chi_l(x')}\\
&\qquad-i\sin(\beta_l/S)a_xe^{-i\chi_l(x)}.
\end{aligned}
\end{equation}

Taking the squared modulus yields the individual probability contributions from the two paths and an interference term:

\begin{equation}
\begin{aligned}
P_{x'}^{(i,j)}
={}&\cos^2(\beta_l/S)|a_{x'}|^2
+\sin^2(\beta_l/S)|a_x|^2\\
&+\sin(2\beta_l/S)\operatorname{Im}
\!\left[a_xa_{x'}^*e^{i[\chi_l(x')-\chi_l(x)]}\right].
\end{aligned}
\end{equation}

The final term arises from coherent interference between the two paths corresponding to the same term with the opposite sign appearing in the probability of state \(|x\rangle\). In particular, for the Dicke initial state in the first layer, \(a_x=a_{x'}=\binom{n}{k}^{-1/2}\), then the interference term is proportional to \(\sin[\chi_1(x')-\chi_1(x)]\) at a fixed mixer angle. This relation shows how the additional control over relative phases provided by the single-qubit terms in PMA-QAOA influences feasible-state measurement probabilities through XY generator exchange, rather than merely increasing the number of parameters.

The above probability relation corresponds strictly to the selected single-edge XY operator, how the relative phase affects the measurement probabilities. The complete mixing layer also contains XY operators on other edges and further interference in subsequent layers. The effect of local-field phase control on final solution quality still needs to be evaluated with the full circuit. The analysis in this section reveals the specific mechanism by which the PMA parameterization influences the measurement distribution, while its actual quality gains and training costs will be further evaluated under a unified experimental protocol.

\hypertarget{sec:3.3}{%
\subsection{Parameter Degrees of Freedom and Training Cost}\label{sec:3.3}}

Section~\ref{sec:3.2} analyzed how independent local-field parameters affect the measurement probabilities of the coupled feasible basis states through relative-phase control under a single-edge XY evolution. This section further relates the degrees of freedom of this structure to the training cost and, building on the PMA design, constructs four nested parameter structures. All structures adopt same Hamiltonian and circuit-structure configurations but differ in the parameter-sharing relationships among the local-field terms and the Ising coupling terms.

The Shared structure adopts the same parameter $\gamma_l$ for all local-field and Ising coupling terms within each layer, corresponding to the standard shared-parameter QAOA. The Block-Shared structure uses $\gamma_l^Z$ and $\gamma_l$ to control the local-field and Ising coupling terms, respectively, within the same layer. PMA further assigns an independent parameter $\gamma_{i,l}$ to each local-field term while retaining parameter sharing among the Ising coupling terms. Full-Cost extends PMA by assigning an independent parameter $\gamma_{ij,l}$ to each Ising coupling term. All four structures use a single shared parameter $\beta_l$ for the ring XY mixer in each layer. With $c_M$ independent cost parameters and one mixer parameter per layer, structure $M$ has $D_M(d)=d(c_M+1)$ trainable parameters at depth $d$. Table~\ref{tab:3-1} summarizes the parameter-sharing structures and their parameter counts, where $m=|\mathcal E_C|$ is the number of nonzero Ising coupling terms.

\begin{table}[t]
\centering\small
\caption{Parameter-sharing structures and parameter counts}\label{tab:3-1}
\setlength{\tabcolsep}{3pt}
\begin{tabular}{>{\raggedright\arraybackslash}p{\dimexpr.22\linewidth-2\tabcolsep\relax}>{\raggedright\arraybackslash}p{\dimexpr.19\linewidth-2\tabcolsep\relax}>{\raggedright\arraybackslash}p{\dimexpr.19\linewidth-2\tabcolsep\relax}>{\raggedright\arraybackslash}p{\dimexpr.19\linewidth-2\tabcolsep\relax}>{\raggedright\arraybackslash}p{\dimexpr.21\linewidth-2\tabcolsep\relax}}
\toprule
Structure & Local-field terms & Ising coupling terms & XY mixer terms & \(D_M(d)\) \\
\midrule
Shared (S) & \(\gamma_l\) & \(\gamma_l\) & \(\beta_l\) & \(2d\) \\
Block-Shared (B) & \(\gamma_l^{Z}\) & \(\gamma_l\) & \(\beta_l\) & \(3d\) \\
PMA (P) & \(\gamma_{i,l}\) & \(\gamma_l\) & \(\beta_l\) & \((n+2)d\) \\
Full-Cost (F) & \(\gamma_{i,l}\) & \(\gamma_{ij,l}\) & \(\beta_l\) & \((n+m+1)d\) \\
\bottomrule
\end{tabular}
\end{table}

The four structures are directly related by parameter constraints. Setting $\gamma_l^{Z}=\gamma_l$ in Block-Shared recovers Shared; setting $\gamma_{i,l}=\gamma_l^{Z}$ for all $i$ in PMA recovers Block-Shared; and setting $\gamma_{ij,l}=\gamma_l$ for all coupling terms in Full-Cost recovers PMA. Therefore, provided that the same parameter ranges admit these equality constraints, each successive structure contains the preceding one as a special case. Let $\mathcal L_M^{*,(p)}$ denote the minimum expectation energy attainable by structure $M\in\{S,B,P,F\}$ at a fixed depth $p$ under ideal global optimization. Then

\begin{equation}
\mathcal L_F^{*,(p)}
\leq\mathcal L_P^{*,(p)}
\leq\mathcal L_B^{*,(p)}
\leq\mathcal L_S^{*,(p)}.
\end{equation}

The growth in the number of parameters does not automatically change the number of logical gates in the quantum circuit. Each layer of all four structures still applies $n$ $R_Z$ gates, $m$ $R_{ZZ}$ gates, and $2nS$ $R_{XX}/R_{YY}$ gates across $S$ Trotter steps. PMA and Full-Cost therefore primarily increase the trainable degrees of freedom rather than the logical gate count or circuit depth. The per-layer parameter counts of Shared and Block-Shared are independent of $n$, whereas PMA has $n+2$ parameters per layer and thus scales linearly with the number of assets. For a dense covariance matrix, $m=n(n-1)/2$, so the per-layer parameter count of Full-Cost scales quadratically with $n$. During variational quantum circuit training, the parameter count directly affects the gradient evaluation cost. For structure $M$, there are $D_M(d)$ trainable parameters at depth $d$. Denoting the $q$-th component of the parameter vector by $\Theta_q$ and holding all other components fixed, the central finite-difference method estimates the corresponding gradient component with step size $\delta$ as

\begin{equation}
\begin{gathered}
\frac{\partial\mathcal L(\Theta)}{\partial\Theta_q}
\approx
\frac{
\mathcal L(\Theta+\delta e_q)
-\mathcal L(\Theta-\delta e_q)
}{2\delta},
\\ q=1,\ldots,D_M(d),
\end{gathered}
\end{equation}

where $e_q$ is the $q$th coordinate unit vector. Each gradient component requires two objective-function evaluations. A full gradient therefore costs $2D_M(d)$ evaluations, and evaluating the objective after the parameter update adds one further evaluation. For a given structure $M$, define the per-update evaluation cost $C_d$ and the cost of $t$ complete updates as

\begin{equation}
\begin{aligned}C_d&=2D_M(d)+1,\\N_{\mathrm{update},M}^{(d)}(t)&=tC_d.\end{aligned}
\end{equation}

Thus, the parameter counts in Table~\ref{tab:3-1} determine both the gradient evaluation cost and the number of updates permitted by a given evaluation budget. Relaxing parameter-sharing constraints enlarges the parameter space but increases the evaluation cost per update, so the additional degrees of freedom may not be fully optimized under limited resources. These evaluation counts are specific to the central finite-difference implementation used here. The resource requirements of parameter-shift rules depend on the gate generators and parameter-sharing structure \citep{ref42}, while adjoint differentiation uses a different computational procedure in classical statevector simulations \citep{ref43}.

\hypertarget{sec:3.4}{%
\subsection{Parameter Transfer and Retraining Strategy}\label{sec:3.4}}

When the circuit is extended from depth $d-1$ to $d$, we transfer the optimized parameters of the shallower circuit to construct an initial point at the new depth and retrain all $D_M(d)$ parameters of the current circuit. Parameter transfer incorporates optimized parameter values into the initialization rather than reducing the optimization dimension at the current depth. The additional evolution layer also changes the effective objective for the existing parameters, which are therefore reoptimized to adapt to the extended circuit. Let $W_{M,d}(\vartheta_{M,d})$ denote the full evolution of layer $d$ for structure $M\in\{S,B,P,F\}$. Then

\begin{equation}
|\psi_{M,d}\rangle
=W_{M,d}(\vartheta_{M,d})|\psi_{M,d-1}\rangle,
\end{equation}

and the objective function at depth $d$ can be written as

\begin{equation}
\begin{aligned}\mathcal L_{M,d}={}&\langle\psi_{M,d-1}|W_{M,d}^{\dagger}(\vartheta_{M,d})\\&\quad\times H_CW_{M,d}(\vartheta_{M,d})|\psi_{M,d-1}\rangle.\end{aligned}
\end{equation}

At depth $d-1$, the existing parameters are optimized for the objective defined by $H_C$. After layer $d$ is added, the effective objective operator for these parameters becomes $W_{M,d}^{\dagger}H_CW_{M,d}$. The XY mixer generally does not commute with $H_C$, so this operator generally differs from $H_C$. Consequently, the stationarity conditions satisfied by the optimal parameters at the preceding depth need not remain satisfied in the extended circuit. This relation shows that parameter transfer constructs an initial point after the depth is increased, whereas retraining the existing layers accommodates the change in the objective and the coupling between parameters across layers introduced by the additional evolution layer. 

Based on this analysis of initialization and adaptation of existing parameters as the circuit depth increases, we combine the parameter continuation method across depths in \citet{ref9} with the retraining strategy for existing layers in \citet{ref24}. Specifically, we initialize parameters by linear interpolation across layers and reoptimize all parameters at the current depth. In the following, $\Theta_M^{(d)}\in\mathbb R^{D_M(d)}$ denotes the parameter vector of structure $M$ at depth $d$. The same training procedure is applied to all four structures.

For each instance, a common pair of initial angles $\gamma_0,\beta_0\sim\mathcal U(0,2\pi)$ is sampled and reused across all four structures. Let ${\Theta}_{M,0}^{(d,l)}$ denote the initial parameter block of layer $l$ at depth $d$, with the mixer parameter followed by the $c_M$ cost parameters. For $l=1,\ldots,d$, the layer parameters are initialized according to the unified rule

\begin{equation}\label{eq:parameter-initialization}
{\Theta}_{M,0}^{(d,l)}=
\begin{cases}
\bigl(\beta_0,\ \gamma_0\mathbf 1_{c_M}^{\mathsf T}\bigr)^{\mathsf T},
&d=1,\\[3mm]
{\Theta}_{M,*}^{(1,1)},
&d=2,\\[2mm]
\begin{aligned}&(1-\lambda_{r,l}){\Theta}_{M,*}^{(d-1,r)}\\&\quad+\lambda_{r,l}{\Theta}_{M,*}^{(d-1,r+1)}\end{aligned},
&d\geq3,
\end{cases}
\end{equation}

Here, $\mathbf 1_{c_M}$ is the all-ones vector of length $c_M$, and ${\Theta}_{M,*}^{(d-1,r)}$ is the layer-$r$ block of the full parameter vector attaining the lowest objective value during training at depth $d-1$. For $d\geq3$, the interpolation weights are
\begin{equation}
\begin{gathered}\lambda_{r,l}=\frac{v_l-u_r}{u_{r+1}-u_r},\\u_r=\frac{r-1}{d-2},\qquad v_l=\frac{l-1}{d-1}.\end{gathered}
\end{equation}

For each current layer $l$ at depth $d\geq3$, select adjacent layers $r$ and $r+1$ of the previous circuit such that $u_r\leq v_l\leq u_{r+1}$, with $r\in\{1,\ldots,d-2\}$. The relative position of $v_l$ within this interval determines the weights $1-\lambda_{r,l}$ and $\lambda_{r,l}$ applied to the corresponding parameter blocks. At each depth, all parameters are reoptimized using Adam \citep{ref34} with central finite-difference gradients:

\begin{equation}
\Theta_{M,t+1}^{(d)}
=\Theta_{M,t}^{(d)}
-\eta\frac{\widehat m_t}{\sqrt{\widehat v_t}+\epsilon}.
\end{equation}

Here, $\widehat m_t$ and $\widehat v_t$ are the bias-corrected moment estimates, with the underlying moment states reset at each new depth. The same learning rate $\eta$ is used across all four parameterizations within each controlled comparison. Algorithm~\ref{alg:layerwise} summarizes the common training procedure. At depth $d$, $B_d$ and $T_d$ denote the objective-function evaluation budget and update limit, respectively. The fixed-budget protocol sets $T_d=\infty$, whereas the fixed-update protocol sets $B_d=\infty$; their experimental settings are specified in Section~\ref{sec:4.1}. \texttt{AdamStep} updates all current parameters and the optimizer moment states using the gradient vector $g$ and learning rate $\eta$.

\begin{algorithm}[tbp]
\caption{Layerwise training under evaluation-budget or update-count constraints}\label{alg:layerwise}
\small
\begin{algorithmic}[1]
\Require $M\in\{S,B,P,F\}$, $p$, $\delta$, $\eta$, random seed, and $\{B_d,T_d\}_{d=1}^{p}$, with $B_d\geq1$
\Ensure Optimal parameters $\Theta_{M,*}^{(p)}$, total evaluation count $N_{\mathrm{total}}$, and parameter-update count $T_{\mathrm{total}}$
\State $(\gamma_0,\beta_0)\gets\Call{RandomInitialize}{\mathrm{seed}}$
\For{$d=1,\ldots,p$}
    \State $\Theta\gets\Theta_{M,0}^{(d)}$ using Eq.~\eqref{eq:parameter-initialization}
    \State $E^*\gets\mathcal L_{M,d}(\Theta)$; $\Theta_{M,*}^{(d)}\gets\Theta$
    \State $N_d\gets0$; $t_d\gets0$
    \While{$t_d<T_d$ \textbf{and} $N_d+C_d\leq B_d$}
        \For{$q=1,\ldots,D_M(d)$}
            \State $g_q\gets\bigl[\mathcal L_{M,d}(\Theta+\delta e_q)-\mathcal L_{M,d}(\Theta-\delta e_q)\bigr]/(2\delta)$
        \EndFor
        \State $g\gets(g_1,\ldots,g_{D_M(d)})^{\mathsf T}$
        \State $\Theta\gets\Call{AdamStep}{\Theta,g,\eta}$
        \State $E\gets\mathcal L_{M,d}(\Theta)$
        \State $N_d\gets N_d+C_d$; $t_d\gets t_d+1$
        \If{$E<E^*$}
            \State $(\Theta_{M,*}^{(d)},E^*)\gets(\Theta,E)$
        \EndIf
    \EndWhile
\EndFor
\State $N_{\mathrm{total}}\gets\sum_{d=1}^{p}N_d$; $T_{\mathrm{total}}\gets\sum_{d=1}^{p}t_d$
\State \Return $\Theta_{M,*}^{(p)},N_{\mathrm{total}},T_{\mathrm{total}}$
\end{algorithmic}
\end{algorithm}

\hypertarget{sec:4}{%
\section{Experiments and Results}\label{sec:4}}

\hypertarget{sec:4.1}{%
\subsection{Experimental Protocol and Evaluation Metrics}\label{sec:4.1}}

This section compares the four parameterization structures defined in Section~\ref{sec:3}, Shared, Block-Shared, PMA, and Full-Cost, using a common quantum circuit configuration and training procedure. The comparison focuses on the trade-off between solution quality and training cost associated with different variational degrees of freedom in the cost evolution. To isolate the effects of parameterization from differences in problem instances and initialization, all four methods use the same Dicke initial state, ring XY mixer, mixer gate order, and initial parameters at depth one for each problem instance. Only the parameter-sharing relations among the \(Z_i\) and \(Z_iZ_j\) terms in the cost layers are varied.

The problem instances are constructed from stock data in the Chinese A-share market. Daily closing prices over a common one-year sample period are obtained through the Tushare Pro daily market data API \citep{ref35}, and daily logarithmic returns are calculated on trading days common to all selected stocks as \(r_{i,t}=\ln\frac{P_{i,t}}{P_{i,t-1}}\), where \(P_{i,t}\) denotes the closing price of asset \(i\) on trading day \(t\). The sample means and covariances are then annualized using 252 trading days to obtain the expected return vector \(\mu\) and covariance matrix \(\Sigma\) \citep{ref36}, which are substituted into the mean--variance model in Section~\ref{sec:2.1} to construct constrained portfolio optimization instances. The experiments cover nine problem sizes, \(n\in\{6,7,8,\ldots,14\}\) with \(k=\lfloor n/2\rfloor\) and 100 random instances per size. Each paired comparison uses the same asset set, \(\mu\), \(\Sigma\), and initial parameters. All four parameterization structures are trained layerwise from depth \(d=1\) to \(p=6\) using the parameter transfer and full-parameter reoptimization procedure in Section~\ref{sec:3.4}. The main experiments use noiseless simulation within the fixed-cardinality feasible subspace and exact evaluation of the objective expectation. Adam is used with a learning rate of \(\eta=0.1\), and gradients are estimated by central finite differences with a step size of \(\delta=0.08\).

We adopt two complementary resource constraints to evaluate training efficiency under a fixed objective-function evaluation budget and solution quality with the same number of parameter updates. The first protocol imposes the same limit on objective function evaluations: at each depth, the number of evaluations required for 40 Adam updates of PMA serves as the common limit, and each structure performs as many updates as this limit permits, given its full-gradient evaluation cost. The second protocol fixes the number of optimization updates: all four structures perform 40 Adam updates at each depth, and the objective-function evaluation costs arising from their different parameter dimensions are recorded separately. The first protocol compares the efficiency of the structures under fixed training resources, whereas the second examines their solution quality and additional cost when given the same number of optimization updates.

Solution quality is evaluated using both the normalized approximation ratio and the optimal-solution probability. Let \(E_{\min}\) and \(E_{\max}\) denote the best and worst cost function values within the feasible set, respectively. The expectation energy corresponding to parameters \(\Theta\) is

\begin{equation}
E(\Theta)=\sum_{x\in\Omega_k}p_{\Theta}(x)f(x),
\end{equation}

and the approximation ratio for the minimization problem is defined as

\begin{equation}
R(\Theta)=\frac{E_{\max}-E(\Theta)}{E_{\max}-E_{\min}}.
\end{equation}

Let \(\mathcal X_{\mathrm{opt}}=\{x\in\Omega_k:f(x)=E_{\min}\}\). The total measurement probability of globally optimal solutions is

\begin{equation}
P_{\mathrm{opt}}(\Theta)=\sum_{x\in\mathcal X_{\mathrm{opt}}}p_{\Theta}(x).
\end{equation}

Here, \(R(\Theta)\) measures how close the expected cost is to the optimal value, and \(P_{\mathrm{opt}}(\Theta)\) denotes the probability of measuring the globally optimal solution. Training cost is primarily measured by the numbers of objective function evaluations and Adam updates, with runtime as a supplementary metric. Methods are compared on paired instances, and we report means, standard deviations across instances, 95\% confidence intervals for the means, and paired differences.

\hypertarget{sec:4.2}{%
\subsection{Comparison of Parameterization Structures Under the Same Evaluation Budget}\label{sec:4.2}}

\begin{figure}[t]
\centering
\includegraphics[width=\linewidth,height=0.78\textheight,keepaspectratio]{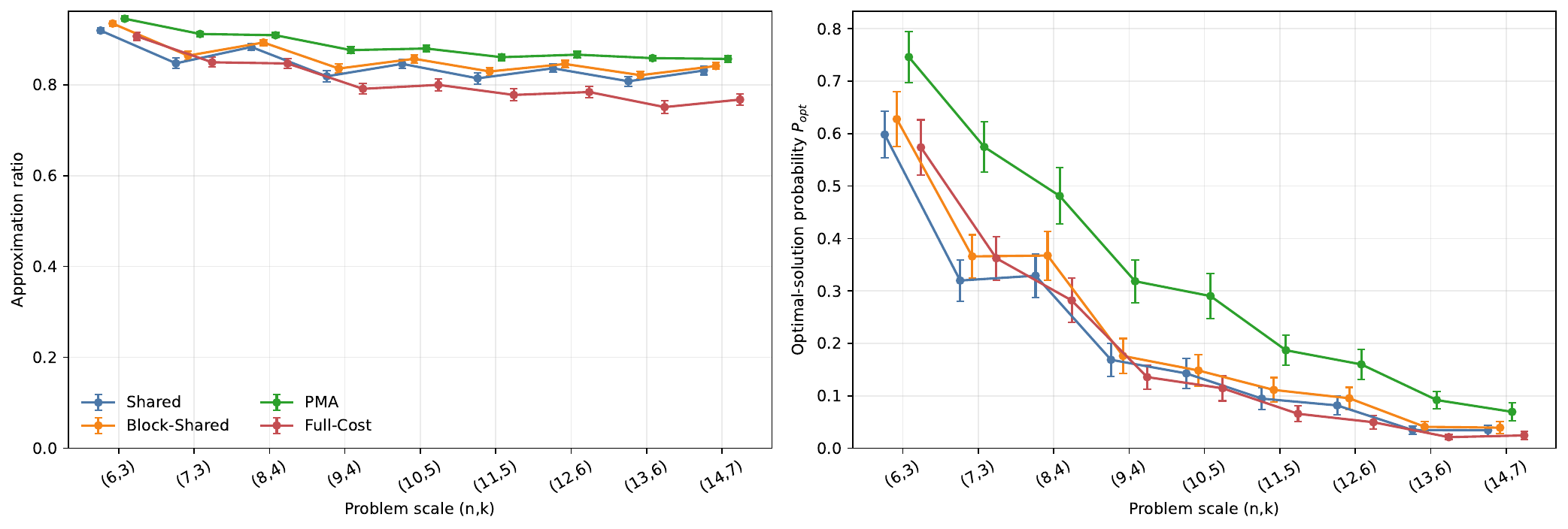}
\caption{Approximation ratios and optimal-solution probabilities of the four parameterization structures under the same objective-function evaluation budget}\label{fig:4-1}
\end{figure}

This section compares the solution quality and actual number of updates of the four parameter structures under the constraint of the same objective-function evaluation budget. Because the per-update cost differs, the structures can complete different numbers of parameter updates. Figure~\ref{fig:4-1} shows the mean approximation ratio and mean optimal-solution probability for the nine problem sizes. Markers indicate sample means over 100 instances, and error bars represent 95\% confidence intervals for the means. PMA achieves the highest mean approximation ratio and mean optimal-solution probability at all nine sizes. Table~\ref{tab:4-1} further reports the mean differences over 100 paired instances at each size. Rows correspond to problem sizes, and columns specify the evaluation metric and the pair of structures compared. The Overall row gives the mean over all paired instances. Values are reported as differences in the original metric units and rounded to three decimal places.

\begin{table}[t]
\centering
\small
\caption{Mean paired differences among the four structures at each problem size under the same objective-function evaluation limit}\label{tab:4-1}
\setlength{\tabcolsep}{7pt}
\renewcommand{\arraystretch}{1.15}
\begin{tabular*}{\linewidth}{@{\extracolsep{\fill}}lccc@{\hspace{1.8em}}ccc@{}}
\toprule
 & \multicolumn{3}{c}{Approximation ratio, $\Delta R$}
 & \multicolumn{3}{c}{Optimal-solution probability, $\Delta P_{\mathrm{opt}}$} \\
\cmidrule(lr){2-4}\cmidrule(l){5-7}
$(n,k)$ & $B-S$ & $P-B$ & $F-P$ & $B-S$ & $P-B$ & $F-P$ \\
\midrule
\((6,3)\) & \(+0.015\) & \(+0.011\) & \(-0.039\) & \(+0.030\) & \(+0.118\) & \(-0.172\) \\
\((7,3)\) & \(+0.017\) & \(+0.048\) & \(-0.062\) & \(+0.046\) & \(+0.209\) & \(-0.212\) \\
\((8,4)\) & \(+0.010\) & \(+0.016\) & \(-0.062\) & \(+0.038\) & \(+0.114\) & \(-0.199\) \\
\((9,4)\) & \(+0.017\) & \(+0.041\) & \(-0.085\) & \(+0.007\) & \(+0.142\) & \(-0.183\) \\
\((10,5)\) & \(+0.011\) & \(+0.023\) & \(-0.080\) & \(+0.006\) & \(+0.142\) & \(-0.176\) \\
\((11,5)\) & \(+0.015\) & \(+0.031\) & \(-0.083\) & \(+0.017\) & \(+0.076\) & \(-0.121\) \\
\((12,6)\) & \(+0.009\) & \(+0.021\) & \(-0.082\) & \(+0.014\) & \(+0.065\) & \(-0.110\) \\
\((13,6)\) & \(+0.013\) & \(+0.038\) & \(-0.108\) & \(+0.006\) & \(+0.051\) & \(-0.071\) \\
\((14,7)\) & \(+0.010\) & \(+0.016\) & \(-0.090\) & \(+0.005\) & \(+0.030\) & \(-0.045\) \\
\midrule
\textbf{Overall} & \(+0.013\) & \(+0.027\) & \(-0.077\) & \(+0.019\) & \(+0.105\) & \(-0.143\) \\
\bottomrule
\end{tabular*}
\end{table}

\begin{figure}[t]
\centering
\includegraphics[width=\linewidth,height=0.78\textheight,keepaspectratio]{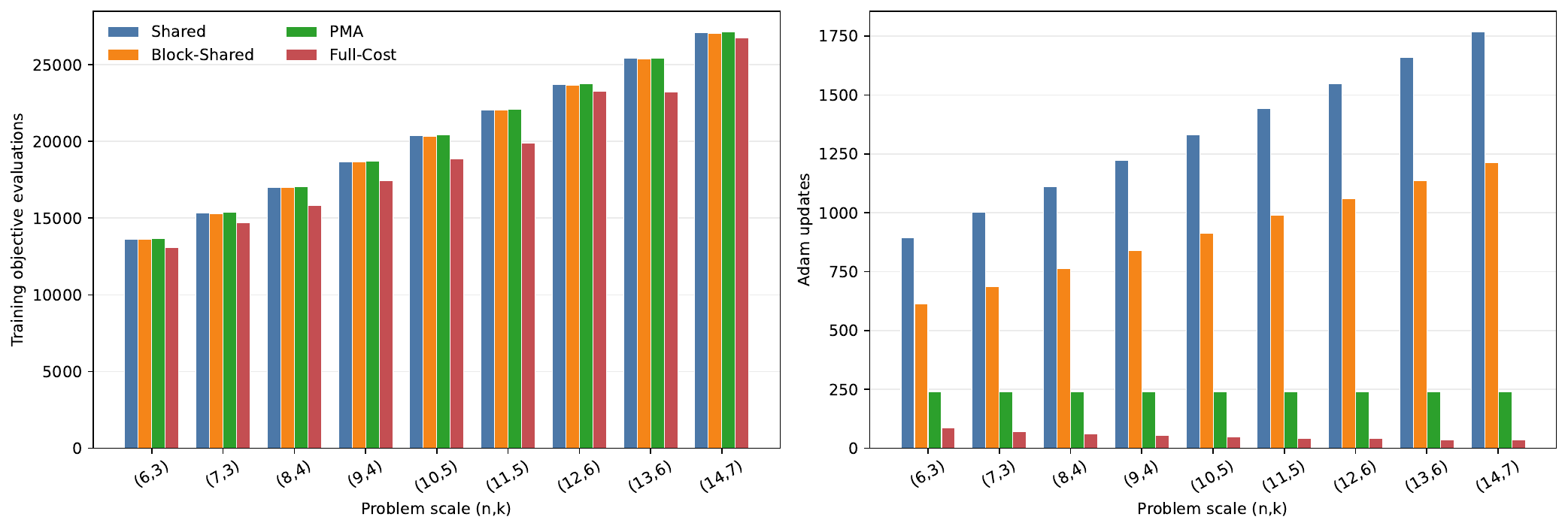}
\caption{Objective function evaluations and Adam updates of the four parameterization structures under the same objective-function evaluation budget}\label{fig:4-2}
\end{figure}

As shown in Table~\ref{tab:4-1}, both metrics for PMA relative to Block-Shared are positive across all sizes. This indicates that assigning independent parameters to individual single-qubit terms yields consistent gains under limited evaluation resources while retaining shared two-qubit and mixer parameters. Compared with Shared, Block-Shared improves the cross-scale average approximation ratio and optimal-solution probability by 0.013 and 0.019, respectively, showing that separating the shared parameters of the single-qubit terms from those of the two-qubit terms can also improve the solution, although the gain is smaller than that obtained by further releasing the independent single-qubit parameters. As the problem size increases from \((6,3)\) to \((14,7)\), the mean approximation ratio of PMA decreases from 0.945 to 0.857, while its optimal-solution probability decreases from 0.746 to 0.070. The optimal-solution probability declines more rapidly as the feasible subspace expands, showing that a favorable expectation energy does not necessarily imply a high probability of measuring an exact optimal solution. Both metrics therefore need to be reported. Under the same evaluation limit, Full-Cost does not realize the potential advantage of its additional variational degrees of freedom. Relative to PMA, its approximation ratio and optimal-solution probability are lower by 0.077 and 0.143 on average, respectively. To explain this result, Figure~\ref{fig:4-2} further presents the actual numbers of objective function evaluations and completed Adam updates for the four structures.

The actual numbers of objective function evaluations used by all four structures are generally close to the common limit. However, differences in the cost of a full gradient lead to substantial differences in the number of updates that can be performed. PMA completes 240 updates at every problem size, whereas Shared and Block-Shared, with fewer parameters, both perform more updates as the problem size increases. The number of evaluations required for one full gradient in Full-Cost grows rapidly with problem size, so its cumulative number of updates instead decreases as the problem size grows. Its actual evaluation count falls slightly below the common limit because the remaining budget is insufficient for next full gradient evaluation, rather than because it is allocated fewer evaluation resources.

The above results indicate that PMA achieves a more favorable trade-off between solution quality and training cost under the same evaluation limit for the problem sizes and common training protocol examined. The lower quality of Full-Cost is consistent with its smaller number of executable updates and should not be taken as evidence that its expressivity is weaker.

\hypertarget{sec:4.3}{%
\subsection{Comparison of Parameterization Structures Under the Same Updates}\label{sec:4.3}}

In Section~\ref{sec:4.2}, the higher per-gradient evaluation cost of Full-Cost limited the number of parameter updates it could complete under the common evaluation budget. To compare the solution quality of the parameterization structures with the same number of updates, we adopt the protocol defined in Section~\ref{sec:4.1}: all four structures are trained layerwise from depth \(d=1\) to \(d=6\), with 40 Adam updates at each depth and 240 updates in total for each instance. Under this protocol, the number of objective function evaluations varies with the parameter dimension, allowing a comparison of solution quality and the corresponding training cost at the same update count.

\begin{figure}[t]
\centering
\includegraphics[width=\linewidth,height=0.78\textheight,keepaspectratio]{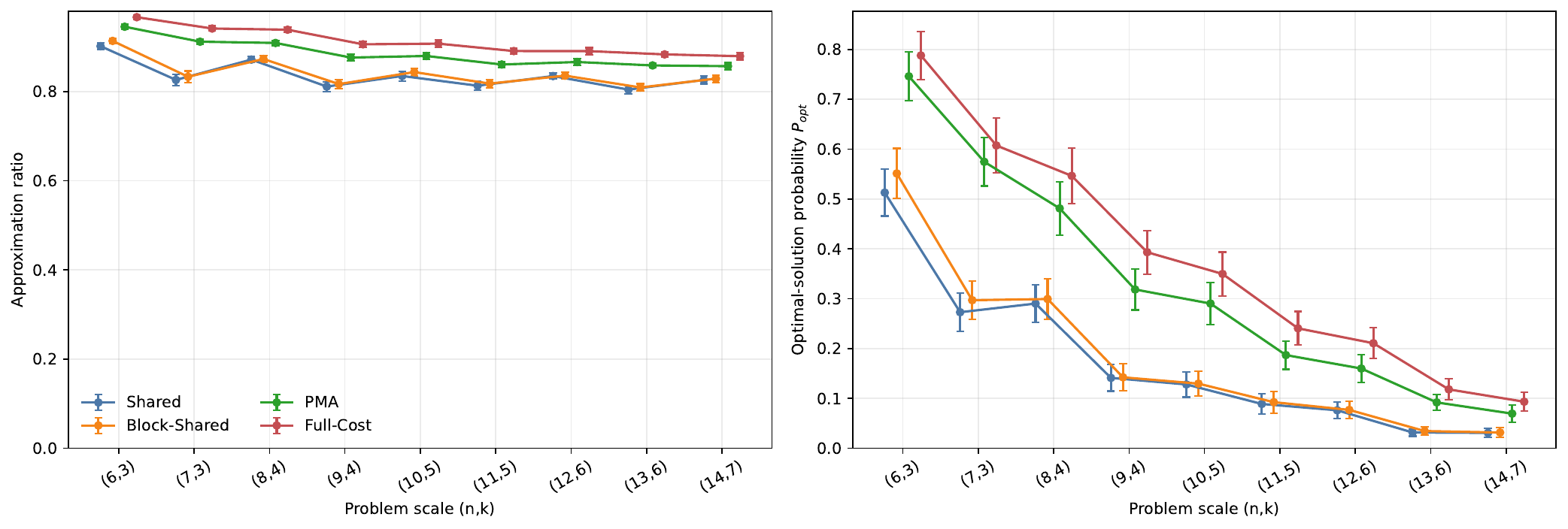}
\caption{Approximation ratios and optimal-solution probabilities of the four parameterization structures with the same number of optimization updates}\label{fig:4-3}
\end{figure}

\begin{table}[t]
\centering
\small
\caption{Mean paired differences at each problem size with the same number of optimization updates}\label{tab:4-2}
\setlength{\tabcolsep}{7pt}
\renewcommand{\arraystretch}{1.15}
\begin{tabular*}{\linewidth}{@{\extracolsep{\fill}}lccc@{\hspace{1.8em}}ccc@{}}
\toprule
 & \multicolumn{3}{c}{Approximation ratio, $\Delta R$}
 & \multicolumn{3}{c}{Optimal-solution probability, $\Delta P_{\mathrm{opt}}$} \\
\cmidrule(lr){2-4}\cmidrule(l){5-7}
$(n,k)$ & $B-S$ & $P-B$ & $F-P$ & $B-S$ & $P-B$ & $F-P$ \\
\midrule
\((6,3)\) & \(+0.012\) & \(+0.032\) & \(+0.021\) & \(+0.038\) & \(+0.195\) & \(+0.042\) \\
\((7,3)\) & \(+0.007\) & \(+0.079\) & \(+0.030\) & \(+0.024\) & \(+0.278\) & \(+0.033\) \\
\((8,4)\) & \(+0.001\) & \(+0.036\) & \(+0.030\) & \(+0.009\) & \(+0.182\) & \(+0.065\) \\
\((9,4)\) & \(+0.006\) & \(+0.060\) & \(+0.030\) & \(+0.001\) & \(+0.176\) & \(+0.075\) \\
\((10,5)\) & \(+0.009\) & \(+0.036\) & \(+0.028\) & \(+0.002\) & \(+0.161\) & \(+0.059\) \\
\((11,5)\) & \(+0.005\) & \(+0.043\) & \(+0.030\) & \(+0.004\) & \(+0.094\) & \(+0.054\) \\
\((12,6)\) & \(+0.001\) & \(+0.031\) & \(+0.024\) & \(+0.001\) & \(+0.083\) & \(+0.051\) \\
\((13,6)\) & \(+0.005\) & \(+0.049\) & \(+0.025\) & \(+0.003\) & \(+0.057\) & \(+0.026\) \\
\((14,7)\) & \(+0.003\) & \(+0.028\) & \(+0.022\) & \(+0.001\) & \(+0.038\) & \(+0.024\) \\
\midrule
\textbf{Overall} & \(+0.005\) & \(+0.044\) & \(+0.027\) & \(+0.009\) & \(+0.140\) & \(+0.048\) \\
\bottomrule
\end{tabular*}
\end{table}

Figure~\ref{fig:4-3} presents the average approximation ratio and average optimal-solution probability of the four parameter structures under a fixed number of updates. The PMA data are drawn from the same training runs as those in Section~\ref{sec:4.2} and do not constitute an independent replication. At all nine problem sizes, mean solution quality decreases in the order Full-Cost, PMA, Block-Shared, and Shared. Table~\ref{tab:4-2} reports the mean paired differences at each size. Relative to Block-Shared, PMA improves the overall mean approximation ratio and optimal-solution probability by 0.044 and 0.140, respectively, indicating that independent single-qubit parameters for individual assets consistently improve the final expectation energy and optimal-solution probability when given the same number of updates. Full-Cost further improves these two metrics over PMA by 0.027 and 0.048, with positive differences at all nine sizes. These results show that independent control of the two-qubit terms provides additional gains in solution quality under the present training protocol.

\begin{figure}[t]
\centering
\includegraphics[width=\linewidth,height=0.78\textheight,keepaspectratio]{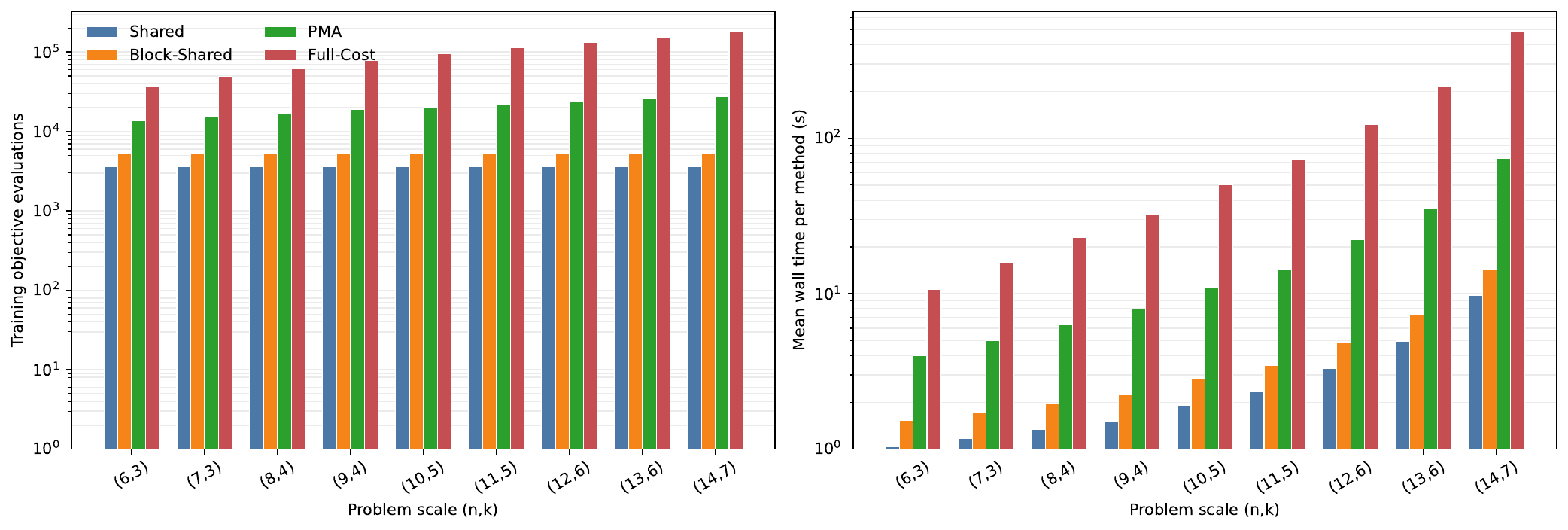}
\caption{Objective function evaluations and mean runtime of the four parameterization structures with the same number of optimization updates}\label{fig:4-4}
\end{figure}

Figure~\ref{fig:4-4} shows the numbers of objective function evaluations and mean runtimes with a fixed number of updates. All four structures complete 240 Adam updates, so differences in their evaluation counts are determined by the numbers of trainable parameters. Runtime reflects the actual overhead of the current subspace simulation implementation and is affected by hardware, concurrent tasks, and system load; it is not used to draw conclusions about computational complexity across platforms. At a fixed circuit depth, Shared and Block-Shared have a constant number of shared parameters per layer, so their evaluation costs are independent of the number of assets \(n\). PMA assigns an independent parameter to each single-qubit term, giving approximately linear growth in both parameter count and evaluation cost with \(n\). Full-Cost further assigns an independent evolution angle to each Pauli-\(ZZ\) coupling term, resulting in approximately quadratic growth in parameter count and evaluation cost with \(n\) for the instances studied. As the problem size increases, the training cost gap between Full-Cost and PMA continues to widen, while the gains in solution quality of Full-Cost over PMA remain relatively limited. Thus, term-wise parameterization of the Pauli-\(ZZ\) coupling terms improves solution quality with a fixed number of updates, but its marginal gains are accompanied by more rapidly increasing gradient evaluation costs.

\begin{figure}[t]
\centering
\includegraphics[width=\linewidth,height=0.78\textheight,keepaspectratio]{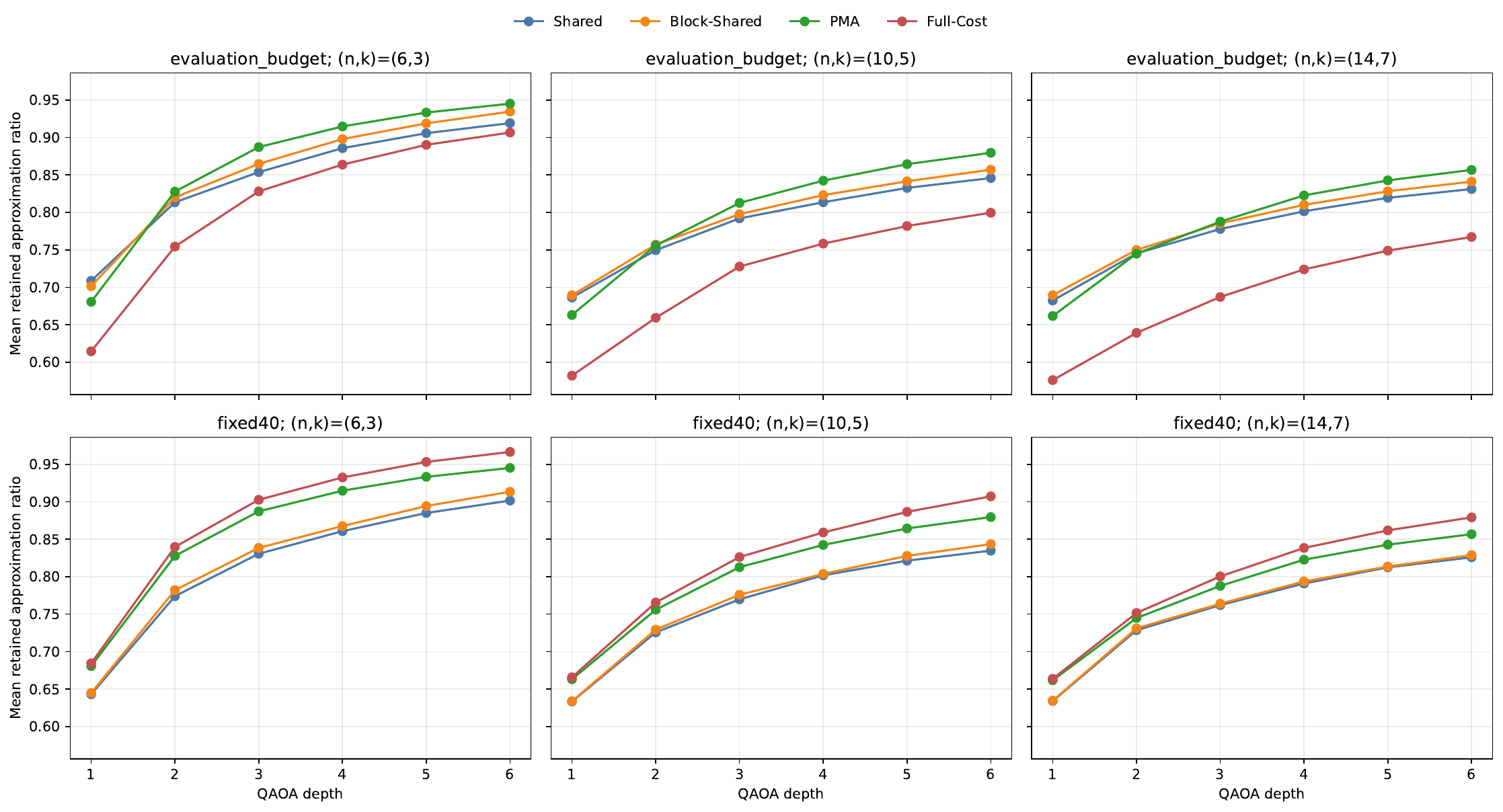}
\caption{Approximation ratios after training at each depth for representative problem sizes under the two resource protocols}\label{fig:4-5}
\end{figure}

To further examine the training progress of different parameter structures as the QAOA depth increases, Figure~\ref{fig:4-5} presents the approximation ratios of the training outputs at each depth for three representative sizes, \((6,3)\), \((10,5)\), and \((14,7)\), under the two resource protocols. For all four parameterization structures, the approximation ratios evaluated at the parameters retained after training at each depth generally improve with circuit depth, indicating that parameter transfer and retraining of all parameters can continuously exploit the additional evolution layers. This ordering is consistent with the final-state results in Figures~\ref{fig:4-1} and~\ref{fig:4-3}, indicating that the performance comparison between parameterization structures depends on the training-resource constraint. For the problem sizes and training protocols examined in this study, PMA achieves a more favorable trade-off between solution quality and training cost under the same evaluation budget by allowing independent single-qubit parameters while retaining shared evolution angles for the Pauli-\(ZZ\) coupling terms. Full-Cost attains higher final solution quality when more objective function evaluations are permitted.

\hypertarget{sec:4.4}{%
\subsection{Solution Quality Gains and Additional Evaluation Costs of PMA and Full-Cost}\label{sec:4.4}}

This section relaxes the update limit used in Section~\ref{sec:4.3} and combines learning-rate decay with an energy-convergence criterion to examine the quality gains and additional evaluation costs of PMA and Full-Cost. The experimental configuration follows Section~\ref{sec:4.3}, with changes only to the learning-rate schedule and stopping strategy. The initial learning rate is set to 0.1. If the normalized cumulative improvement in the best expectation energy found so far does not exceed \(10^{-3}\) over 10 consecutive updates, the learning rate is halved, down to a minimum of \(3.125\times10^{-3}\). At each depth, the number of Adam updates is restricted to between 40 and 600. After the minimum learning rate is reached, at least 20 further updates are performed before applying the stopping criterion based on the normalized energy improvement over the most recent 20 updates:

\begin{equation}
\frac{E_{\mathrm{best}}^{(d)}(t-20)-E_{\mathrm{best}}^{(d)}(t)}{E_{\max}-E_{\min}}\leq 10^{-3},
\end{equation}

where \(d\) is the current training depth, \(t\) is the number of Adam updates at that depth, and \(E_{\mathrm{best}}^{(d)}(t)\) is the lowest expectation energy retained up to \(t\)-th update. The energy range of the feasible solutions for the current instance, \(E_{\max}-E_{\min}\), used to normalize differences in objective-function scale across instances. Training at the current depth terminates under the energy-convergence criterion only when the minimum update count, minimum learning rate, and observation-window conditions above are all satisfied. Otherwise, updates continue until the limit of 600 is reached.

\begin{figure}[t]
\centering
\includegraphics[width=\linewidth,height=0.78\textheight,keepaspectratio]{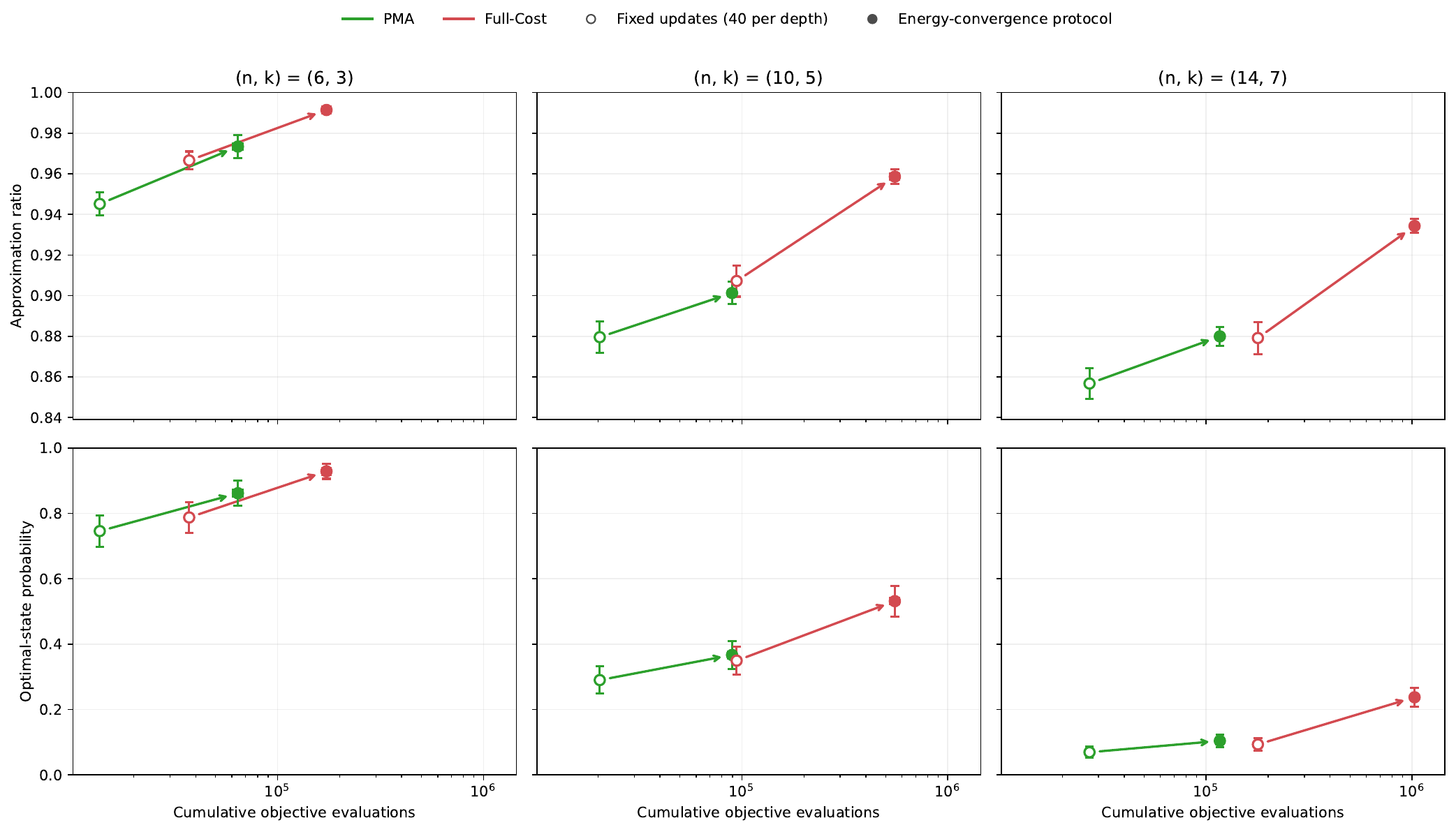}
\caption{Final solution quality and cumulative evaluation cost of PMA and Full-Cost under the fixed-update protocol (40 updates per depth) and the energy-convergence protocol}\label{fig:4-6}
\end{figure}

Figure~\ref{fig:4-6} compares the final solution quality and evaluation cost of PMA and Full-Cost under the fixed-update and energy-convergence training protocols. Open markers correspond to the fixed 40 Adam updates per depth, while filled markers correspond to the protocol combining learning-rate decay with the energy-convergence criterion. The upper and lower panels show the mean approximation ratio and mean optimal-solution probability of the final circuit output, respectively. The horizontal axis gives the mean number of actual objective function evaluations accumulated over all six training depths on a logarithmic scale. Arrows connect the mean results for the same parameterization structure under the two protocols, illustrating the changes in evaluation cost and final solution quality following the protocol adjustment.

For the three representative problem sizes shown in Figure~\ref{fig:4-6}, both PMA and Full-Cost achieve higher mean approximation ratios and mean optimal-solution probabilities after learning-rate decay and the energy-convergence criterion are introduced, accompanied by increased cumulative objective function evaluations. Full-Cost attains higher mean final solution quality under both protocols and larger quality gains following the protocol adjustment, whereas PMA maintains a lower cumulative evaluation cost. To further compare quality improvement with additional evaluation expenditure, we introduce the quality gain per additional evaluation as a metric. For the same instance and parameterization structure, we first define the quality and cost differences between the two protocols as

\begin{equation}
\begin{aligned}
\Delta R&=R_{\mathrm{conv}}-R_{40},\\
\Delta P_{\mathrm{opt}}&=P_{\mathrm{opt,conv}}-P_{\mathrm{opt},40},\\
\Delta N_{\mathrm{eval}}&=N_{\mathrm{eval,conv}}-N_{\mathrm{eval},40}.
\end{aligned}
\end{equation}

The subscripts ``conv'' and ``40'' denote the energy-convergence protocol and the protocol with 40 updates per depth, respectively. We quantify the return on additional training resources by the ratio of the mean quality gain to the mean number of additional evaluations:

\begin{equation}
\eta_R=\frac{\overline{\Delta R}}{\overline{\Delta N}_{\mathrm{eval}}}\times10^4,\qquad
\eta_P=\frac{\overline{\Delta P_{\mathrm{opt}}}}{\overline{\Delta N}_{\mathrm{eval}}}\times10^4.
\end{equation}

\begin{figure}[t]
\centering
\includegraphics[width=\linewidth,height=0.78\textheight,keepaspectratio]{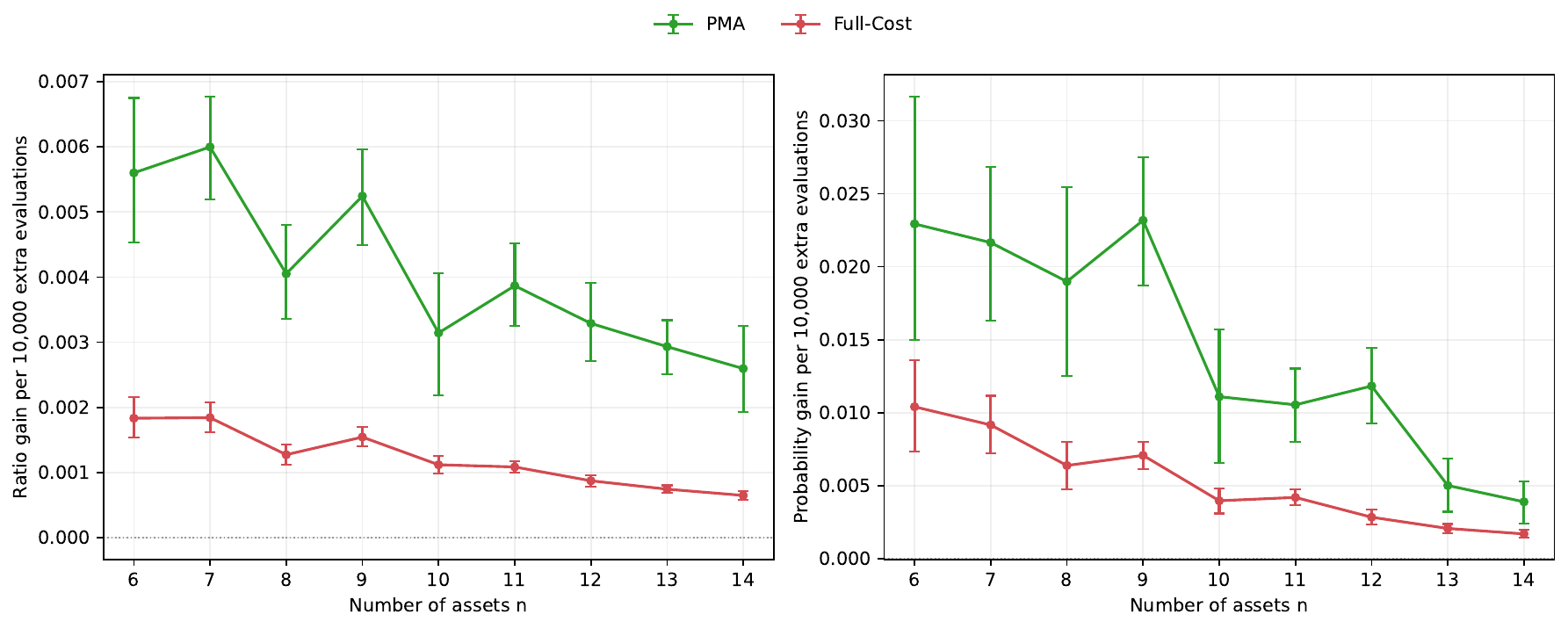}
\caption{Incremental training resource efficiency of PMA and Full-Cost}\label{fig:4-7}
\end{figure}

The overbar denotes an average over paired instances at the same problem size and for the same parameterization structure. The metrics \(\eta_R\) and \(\eta_P\) represent the gains in approximation ratio and optimal-solution probability per additional 10,000 objective function evaluations, respectively. The original signed increments are first aggregated across instances, and the mean quality increment is then divided by the mean additional evaluation count. Together, these metrics characterize the average quality gains obtained from additional evaluations under the specified training protocol and baseline quality. Figure~\ref{fig:4-7} shows how the two incremental efficiency metrics vary with problem size. The left and right panels give the gains in approximation ratio and optimal-solution probability per additional evaluation, respectively, with error bars indicating 95\% confidence intervals obtained by paired bootstrap resampling.

Figure~\ref{fig:4-7} shows that PMA achieves higher values of both incremental resource efficiency metrics than Full-Cost at all nine problem sizes, while the efficiencies of both structures generally decrease as the problem size increases. Thus, over the protocol adjustment examined, PMA obtains greater quality gains per additional evaluation, while improving solution quality for larger instances requires greater evaluation expenditure. Together with Figure~\ref{fig:4-6}, these results show that the higher final solution quality of Full-Cost is accompanied by a greater training cost. This cost difference is consistent with the gradient evaluation analysis in Section~\ref{sec:3.3}: for dense couplings, the cost of a full gradient evaluation grows approximately quadratically with the number of assets for Full-Cost, whereas it remains approximately linear for PMA. The cumulative cost also depends on the actual number of updates performed at each depth. For the instances and layerwise Adam training protocols examined, PMA is therefore better suited to settings that prioritize the efficient use of additional training resources, whereas Full-Cost offers an advantage when more resources are available and final solution quality is the priority.

\hypertarget{sec:4.5}{%
\subsection{Consistency Validation of Simulation Results}\label{sec:4.5}}

To verify the consistency between the subspace implementation and the full quantum-circuit simulation results, this section uses Qiskit \citep{ref37} to construct the circuit shown in Figure~\ref{fig:3-1} and simulates it using Qiskit Aer's \texttt{AerSimulator} with the \texttt{statevector} method. The full circuit simulation applies each gate to a statevector in the \(2^n\)-dimensional Hilbert space, leading to substantially greater computational overhead than evolution within the fixed-cardinality subspace. Repeated circuit evaluations during layerwise gradient-based training further increase the total computational cost. We therefore restrict this validation experiment to problem sizes ranging from \((6,3)\) to \((10,5)\), with 10 paired instances at each size. All four parameterization structures follow the same two training protocols as in the subspace simulations: a common objective-function evaluation limit and a fixed number of parameter updates. The experiment assesses whether the two implementations yield consistent solution quality metrics and performance rankings among the parameterization structures.

Table~\ref{tab:4-3} compares the expectation energy, approximation ratio, and optimal-solution probability obtained from the full quantum circuit and subspace simulations. The maximum absolute discrepancy for each metric do not exceed \(1.08\times10^{-9}\), demonstrating numerical agreement on the instances examined. These results support the use of the subspace implementation for the ideal simulations in Sections~\ref{sec:4.2} and~\ref{sec:4.3}, with reduced memory requirements and computational cost.

\begin{table}[t]
\centering
\small
\caption{Numerical agreement between the full quantum circuit and fixed-cardinality subspace implementations}\label{tab:4-3}
\setlength{\tabcolsep}{8pt}
\renewcommand{\arraystretch}{1.2}
\begin{tabular*}{0.82\linewidth}{@{\extracolsep{\fill}}lc@{}}
\toprule
Metric & Maximum absolute error \\
\midrule
Expectation energy, $E$ & $1.25\times10^{-10}$ \\
Approximation ratio, $R$ & $3.93\times10^{-10}$ \\
Optimal-solution probability, $P_{\mathrm{opt}}$ & $1.08\times10^{-9}$ \\
\bottomrule
\end{tabular*}
\end{table}

\begin{figure}[t]
\centering
\includegraphics[width=\linewidth,height=0.78\textheight,keepaspectratio]{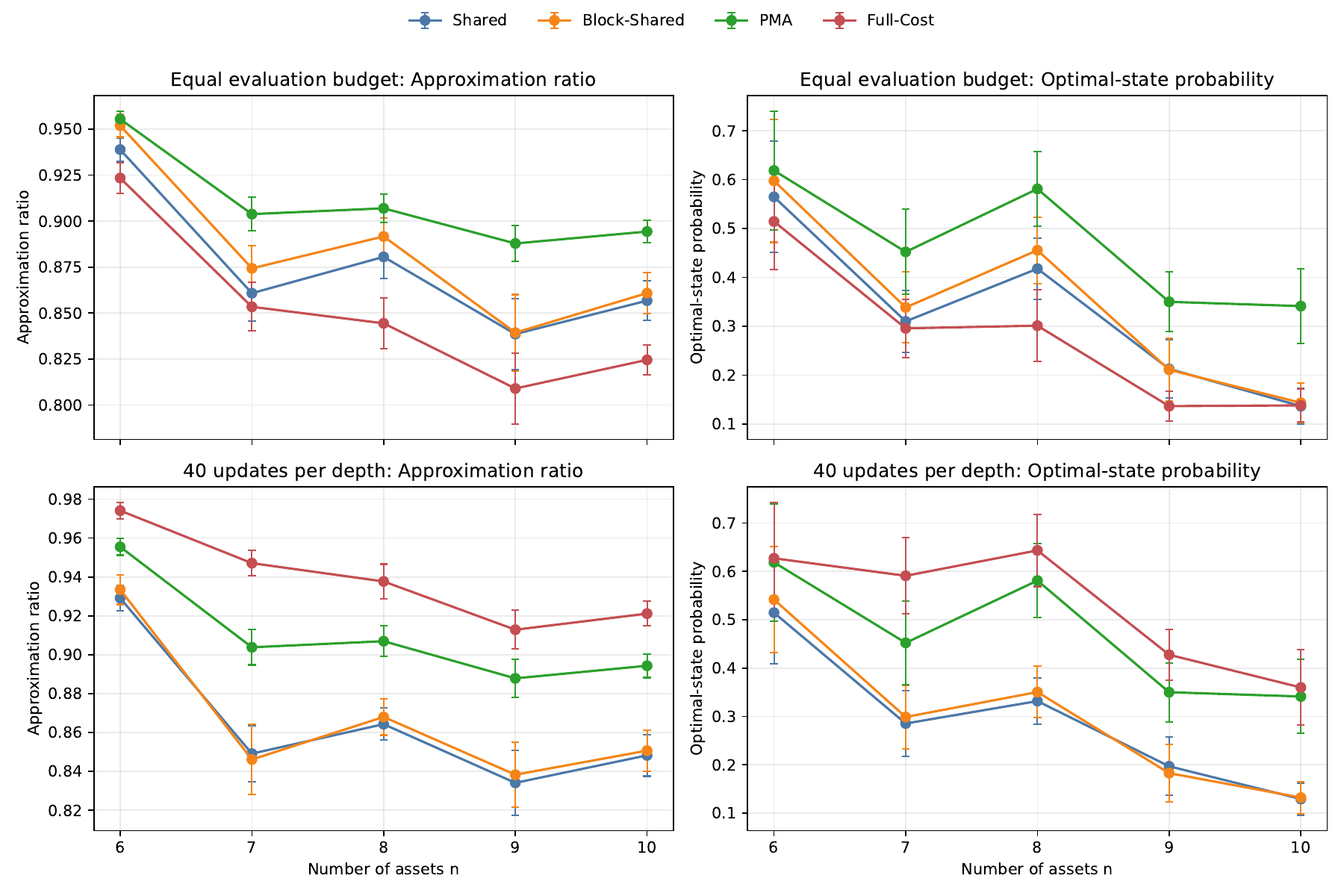}
\caption{Approximation ratios and optimal-solution probabilities from full quantum circuit simulations under the two resource protocols}\label{fig:4-8}
\end{figure}

Figure~\ref{fig:4-8} presents the mean approximation ratio and mean optimal-solution probability obtained from full quantum circuit simulations under the two resource protocols. Markers indicate sample means over 10 instances at each problem size, and error bars represent standard errors of the means. The upper panels correspond to the common objective-function evaluation budget, and the lower panels to 40 Adam updates per depth. With fewer instances than in Sections~\ref{sec:4.2} and~\ref{sec:4.3}, the results are more sensitive to the composition of the instance sample, particularly for the optimal-solution probability, which exhibits more pronounced variation across instances.

As shown in Figure~\ref{fig:4-8}, PMA achieves the highest mean approximation ratio and mean optimal-solution probability at every problem size examined under the common objective-function evaluation budget. With the same number of parameter updates, Full-Cost achieves the highest mean approximation ratio at every size and a higher mean optimal-solution probability overall, but requires more objective function evaluations. These results reproduce the main performance rankings reported in Sections~\ref{sec:4.2} and~\ref{sec:4.3}. For the instances and training settings examined, full quantum circuit simulation thus confirms the solution quality advantage of PMA under limited evaluation resources and the higher quality attained by Full-Cost at a greater evaluation cost when the number of updates is held fixed.

\hypertarget{sec:4.6}{%
\subsection{Parameter Transfer to Noisy Circuits}\label{sec:4.6}}

To assess whether the performance differences among parameterization structures persist under finite sampling and gate noise, we directly transfer the final parameters obtained through numerical optimization in the fixed-cardinality subspace to noisy full circuits. Parameters are taken from both training protocols: the common objective-function evaluation budget and 40 Adam updates per depth. The experiment covers three problem sizes, \((6,3)\), \((8,4)\), and \((10,5)\), with 30 paired instances at each size. Noisy simulations use Qiskit Aer's \texttt{AerSimulator} with the \texttt{density\_matrix} method \citep{ref38}. All circuit gates are transpiled into the \texttt{rz/sx/x/cx} basis gate set \citep{ref39} with optimization level 0. We retain the QAOA circuit configuration used in the preceding experiments and adopt a structured Dicke state-preparation circuit based on controlled rotations \citep{ref33} to reduce the initial-state preparation overhead. For each parameter set, 2048 measurement shots are collected for each of three simulator random seeds. The noise model applies single-qubit depolarizing errors to \texttt{x/sx} gates and two-qubit depolarizing errors to \texttt{cx} gates \citep{ref40}, and introduces symmetric readout errors in the measurement of each qubit \citep{ref41}. The error rates are set to

\begin{equation}
p_{1q}=10^{-4},\quad p_{2q}=5\times10^{-3},\quad p_{\mathrm{readout}}=10^{-2}.
\end{equation}

Gate noise and readout errors can produce measurement outcomes that violate the fixed-cardinality constraint. We therefore apply postselection, retaining only outcomes that satisfy this constraint. The postselected approximation ratio and optimal-solution probability are defined as

\begin{equation}
\begin{aligned}
R_{\mathrm{post}}(\Theta)&=\frac{E_{\max}-\dfrac{\sum_{x\in\Omega_k}p_\Theta(x)f(x)}{\sum_{x\in\Omega_k}p_\Theta(x)}}{E_{\max}-E_{\min}},\\
P_{\mathrm{opt}}^{\mathrm{post}}(\Theta)&=\frac{\sum_{x\in\mathcal X_{\mathrm{opt}}}p_\Theta(x)}{\sum_{x\in\Omega_k}p_\Theta(x)}.
\end{aligned}
\end{equation}

Here, \(\sum_{x\in\Omega_k}p_\Theta(x)\) is the total probability that a noisy measurement outcome belongs to the fixed-cardinality feasible subspace.

\begin{figure}[t]
\centering
\includegraphics[width=\linewidth,height=0.78\textheight,keepaspectratio]{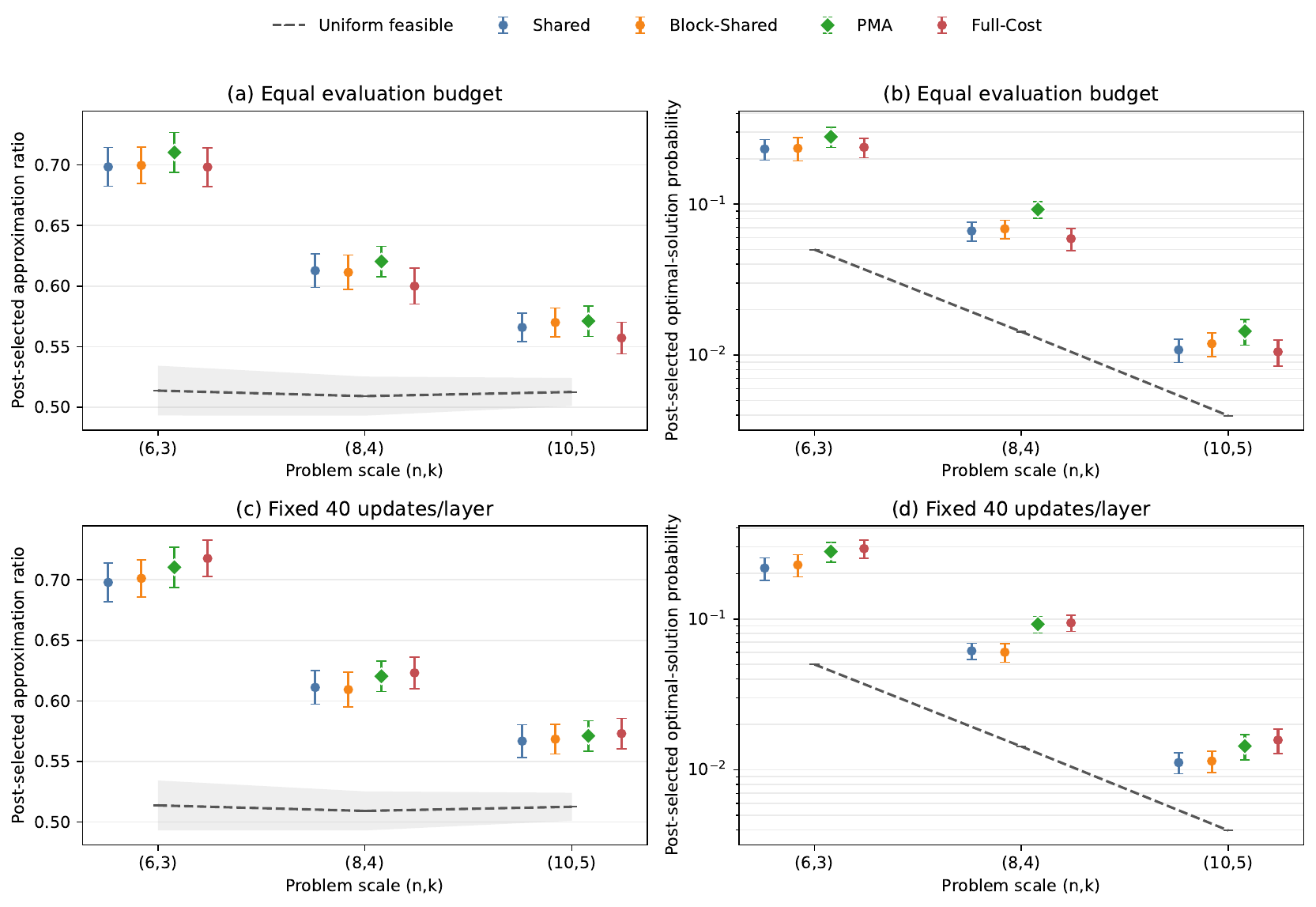}
\caption{Postselected solution quality of noisy circuits with structured Dicke state preparation under the two training resource protocols}\label{fig:4-9}
\end{figure}

Figure~\ref{fig:4-9} presents the postselected approximation ratio and optimal-solution probability under the two training resource protocols. The upper panels correspond to the common objective-function evaluation budget, and the lower panels to 40 Adam updates per depth. The left and right columns show the approximation ratio and optimal-solution probability, respectively. Markers indicate sample means over 30 instances, and error bars represent 95\% confidence intervals for the means. Gray dashed lines denote the baseline obtained by uniform sampling within the fixed-cardinality feasible subspace. All instances in this experiment have a unique optimal solution, giving an optimal-solution probability baseline of \(\binom{n}{k}^{-1}\). The approximation ratio baseline is calculated separately for each instance from the energy distribution of its feasible solutions.

As shown in Figure~\ref{fig:4-9}, PMA achieves the highest postselected approximation ratio and optimal-solution probability at all three problem sizes under the common objective-function evaluation budget, with both metrics exceeding the uniform feasible sampling baseline. Thus, parameters obtained from noiseless training retain an advantage over uniform feasible sampling when transferred to noisy full circuits, yielding a lower expected objective value and a higher optimal-solution probability while preserving the solution quality advantage of PMA under a limited evaluation budget. With 40 updates per depth, Full-Cost achieves the best overall performance in both metrics, consistent with the performance ranking in the noiseless fixed-cardinality subspace experiments. However, differences among the four structures shrink considerably as problem size increases, and the results approach the uniform feasible sampling baseline. The quality gains from term-wise parameterization of the Pauli-\(ZZ\) coupling terms in Full-Cost therefore remain observable in noisy circuits but diminish as circuit noise accumulates.

At a given problem size, all four parameterization structures use the same gate sequence and differ only in how parameters are assigned, resulting in identical transpiled gate counts. Table~\ref{tab:4-4} summarizes the resources required by the full circuits in the \texttt{rz/sx/x/cx} basis gate set. Total gate counts exclude terminal measurement operations.

\begin{table}[t]
\centering\small
\caption{Transpiled circuit depth and basis gate counts of the full circuits}\label{tab:4-4}
\setlength{\tabcolsep}{7pt}
\renewcommand{\arraystretch}{1.2}
\begin{tabular*}{\linewidth}{@{\extracolsep{\fill}}lrrrrrr@{}}
\toprule
 & & \multicolumn{4}{c}{Basis gate counts} & \\
\cmidrule(lr){3-6}
$(n,k)$ & Depth & $R_Z$ & $SX$ & $X$ & $CX$ & Total gates \\
\midrule
\((6,3)\) & 745 & 1144 & 364 & 3 & 442 & 1953 \\
\((8,4)\) & 1099 & 1734 & 532 & 4 & 766 & 3036 \\
\((10,5)\) & 1401 & 2432 & 724 & 5 & 1180 & 4341 \\
\bottomrule
\end{tabular*}
\end{table}

Circuit depth and the counts of all basis gate types increase with problem size. Among these gates, \(CX\) has the highest error rate and is a major factor limiting performance under noise. Under the specified noise model, the expected numbers of \(CX\) error locations, \(N_{\mathrm{CX}}\times p_{2q}\), are 2.21, 3.83, and 5.90 for the three problem sizes, respectively. Assuming approximately independent \(CX\) errors, the corresponding probabilities of no \(CX\) error occurring, \((1-p_{2q})^{N_{\mathrm{CX}}}\), are approximately 0.109, 0.022, and 0.003. This trend accounts for the narrowing performance differences among the structures in Figure~\ref{fig:4-9} as problem size increases. Nevertheless, the postselected results remain above the uniform feasible sampling baseline at all three sizes. Circuits with structured Dicke state preparation thus retain an optimization advantage within the controlled noise model and size range examined, although the scope for scaling to larger problems at these noise levels is limited.

\hypertarget{sec:4.7}{%
\subsection{Comparison with Parameter Transfer and Multi-Angle Training Strategies}\label{sec:4.7}}

This section compares PMA-Adam with the INTERP and FOURIER parameter transfer strategies from \citet{ref9} and the Orbit-MQAOA training strategy from \citet{ref24} under a common objective-function evaluation budget. We compare final solution quality and actual training cost, accounting for budget utilization when assessing performance at comparable evaluation counts. The instances, circuit configuration, simulation method, and common parameter settings follow Section~\ref{sec:4.2}, and the PMA-Adam results are reused directly from that section.

INTERP and FOURIER both use the Shared parameterization structure and the BFGS optimizer, with a central finite-difference step size of 0.01, a gradient stopping tolerance of \(10^{-5}\), and a maximum of 200 updates per local search branch. INTERP transfers optimized parameters to the next depth through interpolation across layers. At depth \(d\), FOURIER uses \(q=d\) frequency components, 10 perturbed restarts, and a perturbation coefficient of 0.6; all transfer and restart branches share the evaluation budget allocated to that depth. PMA-Adam, INTERP, and FOURIER start from the same random parameter initialization and progressively increase the circuit depth to six layers. Orbit-MQAOA assigns independent evolution parameters to each single-qubit local-field term \(Z_i\), each two-qubit Ising coupling term \(Z_iZ_j\) in the cost Hamiltonian, and each mixing edge in the XY mixer. It cyclically optimizes the parameter blocks of individual layers in a circuit with a fixed depth of six. Optimization uses AdaGrad with a learning rate of 0.1, a numerical stability constant of \(10^{-8}\), and a central finite-difference step size of 0.08. The freezing variant freezes a layer when the absolute energy change after an update of that layer is less than 0.001. To assess the effect of this rule on resource use and final solution quality, we also include a control variant without freezing, which continues to update the layers cyclically while retaining the same instances, initial parameters, and update settings. Both variants use the same initial parameters for the six-layer circuit, drawn from a zero-mean Gaussian distribution with a standard deviation of 0.01. The evaluation budget for each method is set by the number of objective function evaluations required for PMA to perform 40 updates at each depth. The budget at depth \(d\) and the cumulative budget are, respectively,

\begin{equation}
B_d=1+40\left[1+2d(n+2)\right],\qquad B=\sum_{d=1}^{6}B_d.
\end{equation}

\begin{figure}[t]
\centering
\includegraphics[width=\linewidth,height=0.78\textheight,keepaspectratio]{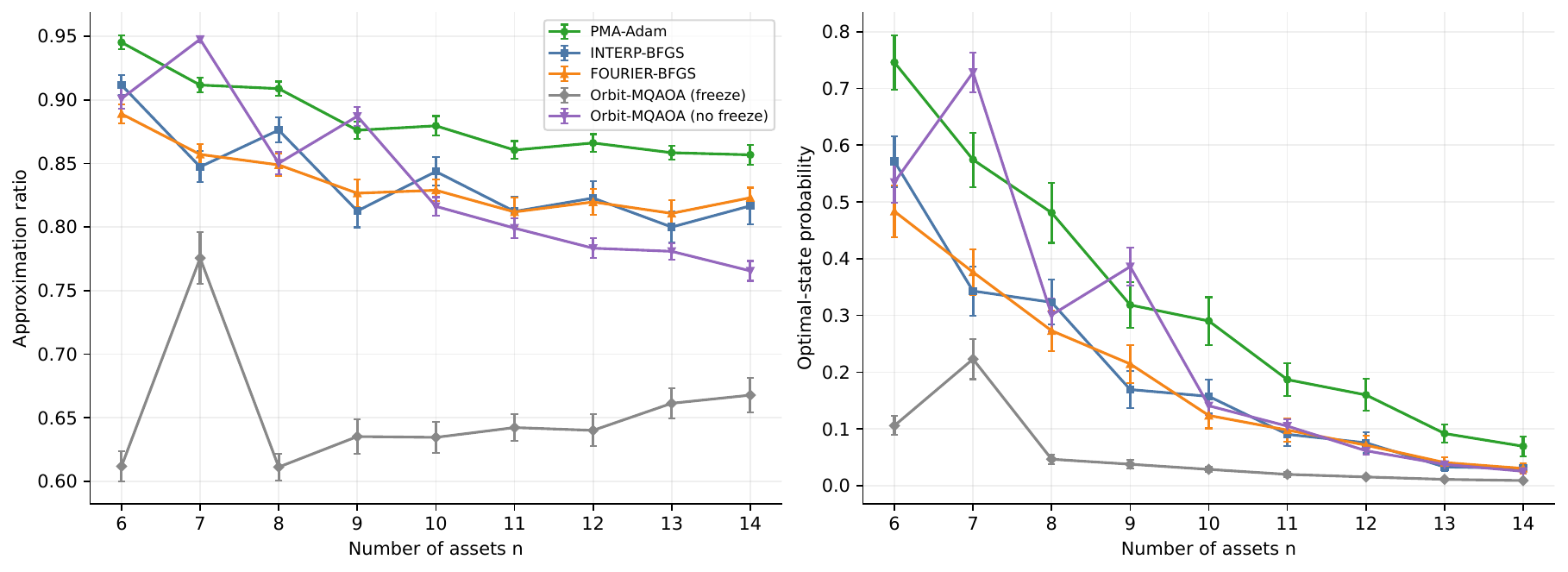}
\caption{Approximation ratios and optimal-solution probabilities of parameter transfer strategies, multi-angle training strategies, and PMA-Adam}\label{fig:4-10}
\end{figure}

Here, \(d(n+2)\) is the number of trainable PMA parameters at depth \(d\). All methods have the same cumulative evaluation budget, although the layerwise training methods and fixed-depth Orbit differ in how this budget is allocated. Each strategy retains its local search stopping or layer-freezing mechanism and may terminate before exhausting the budget. Training also terminates when the remaining budget is insufficient for the next update. Figure~\ref{fig:4-10} presents the mean approximation ratio and mean optimal-solution probability of the five methods at each problem size. Markers indicate sample means over 100 paired instances at each size, and error bars represent approximate 95\% confidence intervals for the means.

Table~\ref{tab:4-5} summarizes the mean solution quality and actual numbers of training evaluations across problem sizes. Each of the nine sizes contains the same number of instances, so all sizes contribute equally to the overall means. Budget utilization is calculated for each instance as the ratio of the actual evaluation count to the corresponding budget and then averaged.

\begin{table}[t]
\centering\small
\caption{Mean solution quality and training resources across problem sizes for methods from the literature and PMA-Adam}\label{tab:4-5}
\setlength{\tabcolsep}{5pt}
\renewcommand{\arraystretch}{1.2}
\begin{tabular*}{\linewidth}{@{\extracolsep{\fill}}lrrrr@{}}
\toprule
 & \multicolumn{2}{c}{Solution quality} & \multicolumn{2}{c}{Training resources} \\
\cmidrule(lr){2-3}\cmidrule(l){4-5}
Method & $R$ & $P_{\mathrm{opt}}$ & Evaluations & Budget utilization \\
\midrule
PMA-Adam & 0.8848 & 0.3243 & 20406.0 & 100.00\% \\
INTERP-BFGS & 0.8381 & 0.1994 & 7251.7 & 37.86\% \\
FOURIER-BFGS & 0.8350 & 0.1902 & 19524.9 & 95.71\% \\
Orbit-MQAOA (with freezing) & 0.6533 & 0.0553 & 5612.6 & 24.80\% \\
Orbit-MQAOA (without freezing) & 0.8367 & 0.2578 & 20359.2 & 99.77\% \\
\bottomrule
\end{tabular*}
\end{table}

As shown in Table~\ref{tab:4-5}, PMA-Adam achieves the highest average approximation ratio and average optimal-solution probability across problem sizes, although the actual evaluation counts differ among methods. INTERP and Orbit with freezing have average budget utilization rates of 37.86\% and 24.80\%, respectively. Their lower solution quality is accompanied by fewer training evaluations, so the comparison reflects the quality and cost attained by each strategy. Disabling the Orbit freezing rule increases budget utilization from 24.80\% to 99.77\%, the average approximation ratio from 0.6533 to 0.8367, and the average optimal-solution probability from 0.0553 to 0.2578. Thus, under the current freezing threshold, continued updates can improve solution quality through additional training investment. FOURIER and Orbit without freezing achieve average budget utilization rates of 95.71\% and 99.77\%, respectively, bringing their actual evaluation counts close to those of PMA. Relative to FOURIER, PMA improves the average approximation ratio and optimal-solution probability by 0.0497 and 0.1341, respectively; the corresponding improvements over Orbit without freezing are 0.0480 and 0.0665. Figure~\ref{fig:4-10} further shows that PMA outperforms FOURIER at all nine problem sizes. Compared with Orbit without freezing, PMA performs better at seven sizes and retains its advantage at larger sizes, whereas Orbit performs better at \((7,3)\) and \((9,4)\). These results indicate an overall solution quality advantage for PMA-Adam at comparable average evaluation counts, with performance differences that depend on problem size.

Using the number of objective function evaluations as a common measure of training resources, this section compares the solution quality of different parameterization structures and depth scheduling strategies under a shared evaluation budget. Considering both solution quality and actual evaluation cost, the results support the combination of PMA and layerwise Adam as an effective approach under limited training resources for the problems and budget settings examined.

\hypertarget{sec:4.8}{%
\subsection{Summary}\label{sec:4.8}}

This chapter focuses on the relationship between solution quality and training cost, comparing parameter structures and training strategies under different resource settings. First, under the same objective-function evaluation budget, PMA achieves the highest average approximation ratio and average optimal-solution probability on all nine sizes; under the same number of updates, Full-Cost achieves higher overall quality but requires more evaluations, indicating that the solution performance of parameter structures is closely related to the available training resources. To further assess the returns from additional training investment, the energy-convergence experiment combines learning-rate decay to extend training. The results show that Full-Cost obtains a larger overall quality gain, while PMA maintains a higher average quality gain per additional evaluation on all nine sizes, further distinguishing final solution quality from training resource efficiency. In terms of implementation validation, the quantum-circuit simulations are numerically consistent with the fixed-cardinality subspace implementation, providing support for the above ideal simulation results. After further transferring the parameters to noisy circuits, the main structural ranking under both resource protocols is still preserved, but the differences among structures shrink as the circuit size increases, indicating that noise accumulation weakens the quality advantage brought by the parameter structures. In addition, comparisons with existing training strategies show that, when the average actual evaluation investment is comparable, PMA-Adam achieves higher cross-scale average quality than FOURIER and non-frozen Orbit-MQAOA, although non-frozen Orbit-MQAOA performs better on some sizes. Taken together, these results show that PMA and its combination with layerwise Adam provide a favorable trade-off between solution quality and evaluation cost under the limited-resource settings examined, with advantages that depend on the training protocol, problem size, and noise level.

\hypertarget{sec:5}{%
\section{Conclusions and Outlook}\label{sec:5}}

Using constrained portfolio optimization as an application, this study investigates selective parameter sharing in the cost evolution of constraint-preserving QAOA circuits with the Dicke initial state and a ring XY mixer, focusing on its effects on solution quality and objective-function evaluation cost. First, starting from the shared-parameter structure, we construct the PMA parameterization by introducing independent evolution parameter offsets for the local-field terms. Each single-qubit local-field term is assigned an independent evolution parameter, while the Ising coupling terms and mixer evolution retain their respective shared parameters within each layer. This extends the variational degrees of freedom while preserving the prescribed gate sequence and logical gate count. Second, an analysis of single-edge XY evolution shows how independent local-field parameters control the relative phases between coupled feasible basis states and affect measurement probabilities through interference, providing a mechanistic explanation of the PMA parameterization. Finally, to assess the quality gains and training costs associated with the additional degrees of freedom, we compare the optimization dimensions and central finite-difference gradient evaluation costs of four nested parameterization structures. Combining linear interpolation of parameters across layers for initialization with retraining of all parameters at the current depth, we evaluate their solution quality and actual evaluation costs under a common layerwise optimization procedure.

Paired experiments based on A-share market data show that the relative solution quality of the parameterization structures depends on how training resources are constrained. Under the same objective-function evaluation budget, PMA achieves the highest average approximation ratio and average optimal-solution probability at every problem size examined. With the same number of parameter updates, however, Full-Cost achieves higher solution quality overall but requires more objective function evaluations. This cost difference is consistent with the parameter scaling analysis: for dense couplings, the parameter count and cost of a full gradient evaluation grow approximately quadratically with the number of assets for Full-Cost, whereas both remain approximately linear for PMA. To further assess the returns on increased training investment, we extend training using learning-rate decay and an energy-convergence criterion. Full-Cost obtains larger overall quality gains, whereas PMA maintains higher average quality gains per additional evaluation at every size, indicating that higher final solution quality does not necessarily imply greater resource efficiency. Comparisons with existing training strategies further show that PMA achieves higher average quality across problem sizes than FOURIER and Orbit-MQAOA without freezing at comparable average evaluation counts, although the latter retains an advantage at some sizes. In addition, quantum circuit simulations consistent with the subspace implementation. Transferring the trained parameters to noisy circuits preserves the main performance rankings under both resource protocols, but the differences among structures shrink as problem size increases. Taken together, these results indicate that selectively assigning independent parameters to the local-field terms provides a favorable trade-off between solution quality and training cost under the limited-resource settings examined. The benefits of further assigning independent parameters to the Ising coupling terms must be assessed in relation to evaluation expenditure, training strategy, and noise conditions.

The scope of these conclusions remains subject to the theoretical analysis and experimental conditions. The single-edge XY analysis explains how local-field parameters affect measurement probabilities but does not establish the final solution quality of the full circuit. Comparisons with existing methods also reflect the combined effects of parameterization, initialization, optimizer, and depth scheduling. Moreover, the circuit simulations and noisy experiments cover a limited range of problem sizes, and the depolarizing and readout error models do not fully represent real device conditions. Building on this work, future research can pursue three directions: adaptive parameterization, hardware implementation, and broader applications. First, fixed parameter-sharing structures could be extended to parameterizations that adapt during training, using gradient information and the remaining evaluation budget to selectively assign independent parameters to local-field and Ising coupling terms and coordinate the number of updates for each parameter block. Such strategies could improve the utilization of limited training resources. Second, hardware connectivity, circuit compilation, and error mitigation could be incorporated to investigate the relationship between parameterization gains and noise accumulation at larger problem sizes and on physical quantum hardware. Finally, selective parameter sharing could be extended to graph optimization problems with equality constraints, such as balanced graph partitioning and sparse subgraph selection with a fixed number of vertices, to assess the trade-off between solution quality and training cost across different objective functions and graph structures.

\subsection*{Author Contributions}
\textit{Shouwei Hu developed the study, conducted the experiments and drafted the manuscript. Xi Li and Zhihao Liu supervised the research and revised the manuscript. All authors read and approved the final manuscript.}

\subsection*{Funding}
This study is supported by the National Natural Science Foundation of China (Grant Nos. 61871120 and 62071240), Natural Science Foundation of Jiangsu Province, China (Grant Nos. BK20191259 and BK20220804), Innovation Program for Quantum Science and Technology (Grant No.2021ZD0302901) and the Jiangsu Funding Program for Excellent Postdoctoral Talent (Grant No. 2022ZB107).\par

\subsection*{Data availability}
\textit{Historical stock market data were obtained through the Tushare Pro API. The portfolio instances and numerical results supporting this study are available from the corresponding author upon reasonable request.}

\subsection*{Code availability}
\textit{The code used in this study is available from the corresponding author upon reasonable request.}

\section*{Declarations}
\subsection*{Competing interests}
\textit{The authors declare no competing interests.}


\begin{thebibliography}{43}
\providecommand{\natexlab}[1]{#1}
\providecommand{\url}[1]{{#1}}
\providecommand{\urlprefix}{URL }
\providecommand{\doi}[1]{\url{https://doi.org/#1}}
\providecommand{\eprint}[2][]{\url{#2}}
 

\bibitem[{Barkoutsos et~al.(2020)Barkoutsos, Nannicini, Robert, Tavernelli, and
  Woerner}]{ref27}
Barkoutsos PK, Nannicini G, Robert A, et~al (2020) {Improving variational
  quantum optimization using CVaR}. Quantum 4:256

\bibitem[{B{\"a}rtschi and Eidenbenz(2019)}]{ref33}
B{\"a}rtschi A, Eidenbenz S (2019) {Deterministic preparation of Dicke states}.
  In: International Symposium on Fundamentals of Computation Theory, Springer,
  pp 126--139

\bibitem[{Bharti et~al.(2022)Bharti, Cervera-Lierta, Kyaw, Haug, Alperin-Lea,
  Anand, Degroote, Heimonen, Kottmann, Menke et~al.}]{ref10}
Bharti K, Cervera-Lierta A, Kyaw TH, et~al (2022) {Noisy intermediate-scale
  quantum algorithms}. Reviews of Modern Physics 94(1):015004

\bibitem[{Blekos et~al.(2024)Blekos, Brand, Ceschini, Chou, Li, Pandya, and
  Summer}]{ref8}
Blekos K, Brand D, Ceschini A, et~al (2024) {A review on quantum approximate
  optimization algorithm and its variants}. Physics Reports 1068:1--66

\bibitem[{Bravyi et~al.(2021)Bravyi, Sheldon, Kandala, McKay, and
  Gambetta}]{ref41}
Bravyi S, Sheldon S, Kandala A, et~al (2021) {Mitigating measurement errors in
  multiqubit experiments}. Physical Review A 103(4):042605.
  \doi{10.1103/PhysRevA.103.042605}

\bibitem[{Bucher et~al.(2026)Bucher, Janetschek, Poppel, Stein,
  Linnhoff-Popien, and Feld}]{ref32}
Bucher D, Janetschek M, Poppel M, et~al (2026) {Constrained quantum
  optimization via iterative warm-start XY-mixers}. New Journal of Physics

\bibitem[{Cerezo et~al.(2021{\natexlab{a}})Cerezo, Arrasmith, Babbush,
  Benjamin, Endo, Fujii, McClean, Mitarai, Yuan, Cincio et~al.}]{ref2}
Cerezo M, Arrasmith A, Babbush R, et~al (2021{\natexlab{a}}) {Variational
  quantum algorithms}. Nature Reviews Physics 3(9):625--644

\bibitem[{Cerezo et~al.(2021{\natexlab{b}})Cerezo, Sone, Volkoff, Cincio, and
  Coles}]{ref29}
Cerezo M, Sone A, Volkoff T, et~al (2021{\natexlab{b}}) {Cost function
  dependent barren plateaus in shallow parametrized quantum circuits}. Nature
  communications 12(1):1791

\bibitem[{Cook et~al.(2020)Cook, Eidenbenz, and B{\"a}rtschi}]{ref31}
Cook J, Eidenbenz S, B{\"a}rtschi A (2020) {The quantum alternating operator
  ansatz on maximum k-vertex cover}. In: 2020 IEEE International Conference on
  Quantum Computing and Engineering (QCE), IEEE, pp 83--92

\bibitem[{Farhi and Harrow(2016)}]{ref7}
Farhi E, Harrow AW (2016) {Quantum supremacy through the quantum approximate
  optimization algorithm}. arXiv preprint arXiv:1602.07674

\bibitem[{Farhi et~al.(2014)Farhi, Goldstone, and Gutmann}]{ref6}
Farhi E, Goldstone J, Gutmann S (2014) {A quantum approximate optimization
  algorithm}. arXiv preprint arXiv:1411.4028

\bibitem[{Fuchs et~al.(2022)Fuchs, Lye, M{\o}ll~Nilsen, Stasik, and
  Sartor}]{ref20}
Fuchs FG, Lye KO, M{\o}ll~Nilsen H, et~al (2022) {Constraint preserving mixers
  for the quantum approximate optimization algorithm}. Algorithms 15(6):202

\bibitem[{Glover et~al.(2018)Glover, Kochenberger, and Du}]{ref14}
Glover F, Kochenberger G, Du Y (2018) {A tutorial on formulating and using QUBO
  models}. arXiv preprint arXiv:1811.11538

\bibitem[{Grant et~al.(2019)Grant, Wossnig, Ostaszewski, and Benedetti}]{ref30}
Grant E, Wossnig L, Ostaszewski M, et~al (2019) {An initialization strategy for
  addressing barren plateaus in parametrized quantum circuits}. Quantum 3:214

\bibitem[{Hadfield et~al.(2019)Hadfield, Wang, O’gorman, Rieffel, Venturelli,
  and Biswas}]{ref17}
Hadfield S, Wang Z, O’gorman B, et~al (2019) {From the quantum approximate
  optimization algorithm to a quantum alternating operator ansatz}. Algorithms
  12(2):34

\bibitem[{He et~al.(2023)He, Shaydulin, Chakrabarti, Herman, Li, Sun, and
  Pistoia}]{ref21}
He Z, Shaydulin R, Chakrabarti S, et~al (2023) {Alignment between initial state
  and mixer improves QAOA performance for constrained optimization}. npj
  Quantum Information 9(1):121

\bibitem[{Herrman et~al.(2022)Herrman, Lotshaw, Ostrowski, Humble, and
  Siopsis}]{ref23}
Herrman R, Lotshaw PC, Ostrowski J, et~al (2022) {Multi-angle quantum
  approximate optimization algorithm}. Scientific Reports 12(1):6781

\bibitem[{{IBM Quantum}(n.d.)}]{ref39}
{IBM Quantum} (n.d.) {Compilation routines: {qiskit.compiler.transpile}}.
  Qiskit API documentation,
  \urlprefix\url{https://quantum.cloud.ibm.com/docs/en/api/qiskit/compiler},
  accessed 7 March 2026

\bibitem[{Jang et~al.(2026)Jang, Chen, Ha, Choi, Lee, Kwon, Zhang, Huang, and
  Ro}]{ref24}
Jang E, Chen Z, Ha D, et~al (2026) {Layerwise retraining and freezing for
  multi-angle QAOA}. Quantum Machine Intelligence 8(1):5

\bibitem[{Javadi-Abhari et~al.(2024)Javadi-Abhari, Treinish, Krsulich, Wood,
  Lishman, Gacon, Martiel, Nation, Bishop, Cross, Johnson, and
  Gambetta}]{ref37}
Javadi-Abhari A, Treinish M, Krsulich K, et~al (2024) {Quantum computing with
  {Qiskit}}. arXiv:2405.08810, \doi{10.48550/arXiv.2405.08810},
  {\href{https://arxiv.org/abs/2405.08810}{{arXiv:2405.08810}}}

\bibitem[{Jones and Gacon(2020)}]{ref43}
Jones T, Gacon J (2020) {Efficient calculation of gradients in classical
  simulations of variational quantum algorithms}. arXiv:2009.02823,
  \urlprefix\url{https://arxiv.org/abs/2009.02823}

\bibitem[{Kandala et~al.(2017)Kandala, Mezzacapo, Temme, Takita, Brink, Chow,
  and Gambetta}]{ref4}
Kandala A, Mezzacapo A, Temme K, et~al (2017) {Hardware-efficient variational
  quantum eigensolver for small molecules and quantum magnets}. nature
  549(7671):242--246

\bibitem[{Kingma and Ba(2014)}]{ref34}
Kingma DP, Ba J (2014) {Adam: A method for stochastic optimization}. arXiv
  preprint arXiv:1412.6980

\bibitem[{Knill(2005)}]{ref40}
Knill E (2005) {Quantum computing with realistically noisy devices}. Nature
  434(7029):39--44. \doi{10.1038/nature03350}

\bibitem[{Kordonowy and Leipold(2026)}]{ref22}
Kordonowy S, Leipold H (2026) {The Lie algebra of XY-mixer topologies and warm
  starting QAOA for constrained optimization}. npj Quantum Information 12(1):61

\bibitem[{Lucas(2014)}]{ref13}
Lucas A (2014) {Ising formulations of many NP problems}. Frontiers in physics
  2:5

\bibitem[{Markowitz(1952)}]{ref12}
Markowitz H (1952) {Portfolio Selection}. The Journal of Finance 7(1):77--91.
  \doi{10.1111/j.1540-6261.1952.tb01525.x}

\bibitem[{McClean et~al.(2016)McClean, Romero, Babbush, and
  Aspuru-Guzik}]{ref5}
McClean JR, Romero J, Babbush R, et~al (2016) {The theory of variational hybrid
  quantum-classical algorithms}. New Journal of Physics 18(2):023023

\bibitem[{McClean et~al.(2018)McClean, Boixo, Smelyanskiy, Babbush, and
  Neven}]{ref28}
McClean JR, Boixo S, Smelyanskiy VN, et~al (2018) {Barren plateaus in quantum
  neural network training landscapes}. Nature communications 9(1):4812

\bibitem[{Moll et~al.(2018)Moll, Barkoutsos, Bishop, Chow, Cross, Egger,
  Filipp, Fuhrer, Gambetta, Ganzhorn et~al.}]{ref11}
Moll N, Barkoutsos P, Bishop LS, et~al (2018) {Quantum optimization using
  variational algorithms on near-term quantum devices}. Quantum Science and
  Technology 3(3):030503

\bibitem[{Mugel et~al.(2022)Mugel, Kuchkovsky, S{\'a}nchez,
  Fern{\'a}ndez-Lorenzo, Luis-Hita, Lizaso, and Or{\'u}s}]{ref16}
Mugel S, Kuchkovsky C, S{\'a}nchez E, et~al (2022) {Dynamic portfolio
  optimization with real datasets using quantum processors and quantum-inspired
  tensor networks}. Physical Review Research 4(1):013006

\bibitem[{Peruzzo et~al.(2014)Peruzzo, McClean, Shadbolt, Yung, Zhou, Love,
  Aspuru-Guzik, and O’brien}]{ref3}
Peruzzo A, McClean J, Shadbolt P, et~al (2014) {A variational eigenvalue solver
  on a photonic quantum processor}. Nature communications 5(1):4213

\bibitem[{Preskill(2018)}]{ref1}
Preskill J (2018) {Quantum computing in the NISQ era and beyond}. Quantum 2:79

\bibitem[{{Qiskit Aer development team}(n.d.)}]{ref38}
{Qiskit Aer development team} (n.d.) {{AerSimulator}}. Qiskit Aer API
  documentation,
  \urlprefix\url{https://qiskit.github.io/qiskit-aer/stubs/qiskit_aer.AerSimulator.html},
  accessed 7 March 2026

\bibitem[{Ruan et~al.(2023)Ruan, Yuan, Xue, and Liu}]{ref19}
Ruan Y, Yuan Z, Xue X, et~al (2023) {Quantum approximate optimization for
  combinatorial problems with constraints}. Information Sciences 619:98--125

\bibitem[{Sureshbabu et~al.(2024)Sureshbabu, Herman, Shaydulin, Basso,
  Chakrabarti, Sun, and Pistoia}]{ref26}
Sureshbabu SH, Herman D, Shaydulin R, et~al (2024) {Parameter setting in
  quantum approximate optimization of weighted problems}. Quantum 8:1231

\bibitem[{Tsay(2010)}]{ref36}
Tsay RS (2010) {Analysis of Financial Time Series}, 3rd edn. John Wiley \&
  Sons, Hoboken, NJ, \doi{10.1002/9780470644560}

\bibitem[{{Tushare}(n.d.)}]{ref35}
{Tushare} (n.d.) {{Tushare Pro} documentation: {A}-share daily market data
  (daily {API})}. Online API documentation,
  \urlprefix\url{https://tushare.pro/document/2?doc_id=27}, accessed 7 March
  2026

\bibitem[{Venturelli and Kondratyev(2019)}]{ref15}
Venturelli D, Kondratyev A (2019) {Reverse quantum annealing approach to
  portfolio optimization problems}. Quantum Machine Intelligence 1(1):17--30

\bibitem[{Wang et~al.(2018)Wang, Hadfield, Jiang, and Rieffel}]{ref25}
Wang Z, Hadfield S, Jiang Z, et~al (2018) {Quantum approximate optimization
  algorithm for MaxCut: A fermionic view}. Physical Review A 97(2):022304

\bibitem[{Wang et~al.(2020)Wang, Rubin, Dominy, and Rieffel}]{ref18}
Wang Z, Rubin NC, Dominy JM, et~al (2020) {XY mixers: Analytical and numerical
  results for the quantum alternating operator ansatz}. Physical Review A
  101(1):012320

\bibitem[{Wierichs et~al.(2022)Wierichs, Izaac, Wang, and Lin}]{ref42}
Wierichs D, Izaac J, Wang C, et~al (2022) {General parameter-shift rules for
  quantum gradients}. Quantum 6:677. \doi{10.22331/q-2022-03-30-677}

\bibitem[{Zhou et~al.(2020)Zhou, Wang, Choi, Pichler, and Lukin}]{ref9}
Zhou L, Wang ST, Choi S, et~al (2020) {Quantum approximate optimization
  algorithm: Performance, mechanism, and implementation on near-term devices}.
  Physical Review X 10(2):021067

\end{thebibliography}
\end{document}